\ifx\XeTeXversion\undefined\ifdefined\pdfoutput\pdfoutput=1\fi\fi
\documentclass[10pt,letterpaper]{article}

\usepackage[margin=0.88in]{geometry}
\usepackage{amsmath}
\usepackage{iftex}
\ifPDFTeX
  \usepackage[T1]{fontenc}
  \usepackage{newtxtext}
  \usepackage{newtxmath}
  \usepackage[scaled=0.85]{inconsolata}
\else
  \usepackage{newtxtext}
  \usepackage{newtxmath}
\fi
\usepackage{bm}
\usepackage{microtype}
\usepackage{booktabs}
\usepackage{placeins}
\usepackage{multirow}
\usepackage{array}
\usepackage{tabularx}
\usepackage{graphicx}
\usepackage{xcolor}
\usepackage{enumitem}
\usepackage{caption}
\usepackage{subcaption}
\usepackage[nobottomtitles*]{titlesec}

\usepackage{fancyhdr}
\usepackage[numbers,sort&compress]{natbib}
\usepackage[colorlinks=true,linkcolor=blue!55!black,citecolor=blue!55!black,urlcolor=blue!55!black]{hyperref}

\definecolor{accentblue}{RGB}{24,62,118}
\definecolor{subtlegray}{RGB}{95,105,120}
\definecolor{rulegray}{RGB}{210,216,226}

\titleformat{\section}{\large\bfseries\color{accentblue}}{\thesection}{0.7em}{}
\titleformat{\subsection}{\normalsize\bfseries\color{black!85}}{\thesubsection}{0.6em}{}
\titleformat{\subsubsection}{\normalsize\bfseries\color{black!85}}{\thesubsubsection}{0.5em}{}
\titlespacing*{\section}{0pt}{13pt plus 3pt minus 2pt}{5pt plus 2pt}
\titlespacing*{\subsection}{0pt}{9pt plus 2pt minus 1pt}{3.5pt plus 1pt}

\renewcommand{\headrulewidth}{0.4pt}
\renewcommand{\headrule}{\hbox to\headwidth{\color{rulegray}\leaders\hrule height \headrulewidth\hfill}}

\newcolumntype{L}[1]{>{\raggedright\arraybackslash}p{#1}}
\newcolumntype{R}[1]{>{\raggedleft\arraybackslash}p{#1}}
\newcolumntype{Y}{>{\raggedright\arraybackslash}X}
\newcommand{\tablenote}[1]{%
  \vspace{3pt}%
  \par\noindent\begin{minipage}{\linewidth}%
  \scriptsize\raggedright\setlength{\parskip}{1.6pt}#1%
  \end{minipage}%
}
\setlist[itemize]{itemsep=2.5pt,topsep=3.5pt,leftmargin=1.4em}
\setlist[enumerate]{itemsep=2.5pt,topsep=3.5pt,leftmargin=1.6em}
\newcommand{\includeorplaceholder}[3]{%
  \IfFileExists{#1}{%
    \includegraphics[width=#2]{#1}%
  }{%
    \fbox{\parbox[c][4.8cm][c]{#2}{\centering\small\ttfamily [PENDING\_FIGURE]\\\detokenize{#1}\\[4pt]\normalfont\footnotesize #3}}%
  }%
}

\begin{document}

\thispagestyle{plain}
{\color{accentblue}\hrule height 1.8pt}
\vspace{5pt}
{\Large\bfseries\raggedright
Fenjue \& Sharinga: Dual-Loop Verifiable Recursive Self-Improvement for Extreme Single-Stream and Multi-Concurrency LLM Serving\par}
\vspace{3pt}
{\small\raggedright
Xiyang Chen (Az), Enmao Lv, Wei Wei, Pengbin Lv, Chenglong Pan, Jingxuan Peng, Shuaishuai Han, Guangya Jiang, Shaojun Luo, Xin Tang, Guangyue Chen, Yinzhen He, Zheng Zhang, Jintao Han, Wenjie Liu, Xiaojing Shao, Yao Deng\par}
\vspace{2pt}
{\small Baidu Inc. \hfill {\color{subtlegray} Technical Report --- December 2026}\par}
\vspace{4pt}
{\color{rulegray}\hrule height 0.6pt}
\vspace{7pt}

\noindent\textbf{\color{accentblue}Abstract}\vspace{3pt}

Interactive reasoning and agentic tool chains make single-stream decoding latency as decisive as cluster throughput, yet production deployments still split bare-metal single-stream runtimes from general-purpose serving engines. We close this divide directly atop vanilla upstream SGLang for sparse Mixture-of-Experts (MoE) DeepSeek-V4.1-Flash serving across two frozen checkpoints (1017 and 1214; 0/40 base layers touched, $\Delta\text{NLL}{=}0.0$). Our unified zero-intrusion engine combines hardware Programmatic Dependent Launch (PDL) relays, five-branch Device Burst Graphs with frozen-backbone dual-round cyclic drafting (DLoop), exact pigeonhole \texttt{BlockAmax-Skip} pruning ($-87\%$ sparse-indexer KV-score reads), and batch-gated energy-first dispatch under constant-$P_{\text{TDP}}$ throttling.

To build this stack---humans setting physical models, architectures, and verification contracts while agents synthesized \textbf{all CUDA, SASS, and engine optimization code} (zero lines hand-written)---we introduce \textbf{Fenjue \& Sharinga}:\footnote{We name our verifiable-evolution crucible \emph{Fenjue} and our offline glass-box observability stack \emph{Sharinga}.} an automated \textbf{Dual-Loop Verifiable Recursive Self-Improvement (RSI)} factory pairing offline X-Ray diagnostics with a resident virtual-memory crucible ($\sim 16$\,ms flag-only resets without graph recapture, sub-minute bit-exact screens, and default-off binary equivalence). Across $>1{,}500$ GPU candidates, it compressed short-to-medium-context $\text{BS}{=}1$ bring-up across six model families to $1.5$--$3$ days (with full context-length and multi-BS matrix coverage taking $3$--$7$ days) and falsified six dead ends.

On vanilla TP8+EP1 SGLang, 1017 matches full lossless public accuracy, while one lossless 1214 engine at production $T{=}1.0$ delivers $1.4\text{k}$--$2.1\text{k}$\,tok/s on open chat/code ($\text{BS}{=}1$), $3.25\text{k}$\,tok/s on Fixed8k, and $1.83\text{k}$\,tok/s at $950\text{K}$ context, scaling pure decode to $14.3\text{k}$--$21.2\text{k}$\,tok/s at $\text{BS}{=}64$ and cutting TP4 energy $9.2\times$.

\vspace{2pt}
\begin{figure}[!htb]
  \centering
  \includeorplaceholder{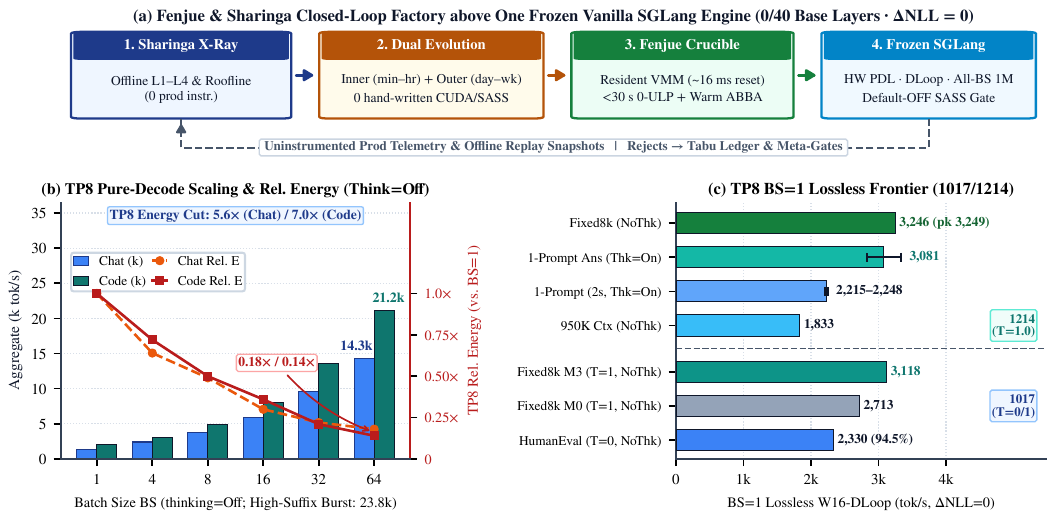}{0.94\linewidth}{Fenjue \& Sharinga Closed-Loop Factory and Unified Vanilla SGLang Lossless Frontier}
  \caption{Overview and unified vanilla SGLang lossless frontier ($\Delta\text{NLL}{=}0.0$). (a)~Closed-loop \emph{Sharinga} X-Ray, Dual-Loop Evolution, and \emph{Fenjue} resident-VMM crucible atop one frozen SGLang engine. (b)~TP8 pure-decode scaling ($\text{BS}{=}1{\to}64$, thinking=Off) reaching $14.3\text{k}$ chat and $21.2\text{k}$ code tok/s while cutting energy up to $7\times$ (TP4 cuts $9.2\times$, Table~\ref{tab:sglang-tp4}). (c)~Tiered TP8 single-stream frontier across 1017 public/ABBA and 1214 production cohorts (exact metrics in Table~\ref{tab:sglang-bs1-dloop}).}
  \label{fig:hero}
\end{figure}

% ============================================================================
\section{Introduction}
\label{sec:intro}
% ============================================================================

Production LLM serving has long obeyed the datacenter ledger: maximizing aggregate cluster throughput to minimize cost per million tokens. As reasoning models generate multi-thousand-token chains of thought and agentic workflows execute serial tool sequences, the interactive user's ledger has become equally decisive. Parallelism can fan out independent subtasks, yet every sequential reasoning step must wait on a single token stream.

We target sparse Mixture-of-Experts (MoE) architectures exemplified by DeepSeek-V4.1-Flash~\cite{deepseek2026v41flash}, building on DeepSeek-V3~\cite{deepseek2024v3}. Its forty heterogeneous target layers pair routed FP4 experts under top-6 routing with a shared FP8 expert, compressed sparse KV cache, and a three-layer Multi-Token Prediction (MTP) draft head. Single-stream decoding speed obeys a direct ratio:
\begin{equation}
  \text{tok/s} = \frac{\mathbb{E}[C]}{\mathbb{E}[t_{\text{step}}]},
  \label{eq:tps}
\end{equation}
where $C$ is the number of verified tokens committed per speculative round and $t_{\text{step}}$ is end-to-end wall-clock step latency across drafting, communication, verification, acceptance, and synchronization ($T$ denotes sampling temperature exclusively throughout this report). Pushing both terms toward physical silicon limits without altering the output distribution---while scaling cleanly inside one engine from single-stream decoding to high concurrency and $1\text{M}$ context---requires unifying silicon physics, hardware-native kernel orchestration, and an incorruptible automated verification loop.

\paragraph{Three Silicon-Driven Pivots Across 120 Days.}
Our unified engine emerged from three empirical pivots standing on open-source pioneers: (1)~\emph{Phase~I (Persistent-Kernel Baseline Analysis)} evaluated a persistent-kernel baseline inspired by TileRT~\cite{tileai2025tilert} on 78-layer GLM-5.1, forging our \emph{Sharinga} observability stack while revealing monolithic megakernel occupancy ceilings; (2)~\emph{Phase~II (Hardware PDL Relays \& Cyclic Drafting)} explored the specialist-kernel hardware-PDL handoff paradigm publicly introduced in Baseten's \texttt{deepseek-ultrafast}~\cite{baseten2026ultrafast} alongside lossless dual-round cyclic drafting from Gu et al.\ (DLoop~\cite{dloop2026}) on an early non-redistributed internal prototype (with zero code carried into our SGLang engine); and (3)~\emph{Phase~III (Unified Vanilla SGLang Flagship)}, inspired by this publicly described hardware-PDL handoff paradigm, independently implemented DeepSeek-V4.1 inference operators and graph orchestration optimizations (40-layer PDL, DLoop, hardware multicast, exact-skip, and post-capture scheduling) from scratch atop upstream open-source SGLang (Apache-2.0)~\cite{zheng2024sglang} via additive, default-off extensions---surpassing our early prototype outright by $10\%$ at matched width while unifying $\text{BS}{=}1$--$64$ and $1\text{M}$ context in one serving stack and eliminating the per-rank throughput-density cliff of single-stream-only clusters. Across the campaign, coding agents executed $>1{,}500$ GPU candidates with zero lines of human-written CUDA, SASS, or inference-engine optimization code (Section~\ref{sec:factory}).

\paragraph{Contributions.}
We organize this report \emph{engine-first, factory-second} so serving engineers immediately reach silicon physics and production architecture before the automated factory that produced them:
\begin{enumerate}
  \item \textbf{Silicon Physics of Sparse-MoE Serving (Section~\ref{sec:physics}):} We unify a three-tier TP8 physical roofline, a two-component sparse-MoE verification model (smooth active-expert union tax $U(W)$ plus schedule-dependent SM-wave quantization steps), the \emph{Critical-Path Pricing Law}, and the constant-$P_{\text{TDP}}$ \emph{Power-Wall Reversal} ($\eta_P < 1$).
  \item \textbf{Unified Lossless Engine atop Vanilla SGLang (Section~\ref{sec:engine}):} We codify three production hardware-PDL field rules, five-branch Device Burst Graphs with frozen-backbone DLoop, exact pigeonhole \texttt{BlockAmax-Skip} ($-87\%$ sparse-indexer KV-score reads), and batch-gated All-BS dispatch inside one zero-intrusion stack ($\Delta\text{NLL}{=}0.0$, 0/40 base layers touched).
  \item \textbf{End-to-End Evaluation, 950K Context, Multi-BS, and PD Proof (Section~\ref{sec:eval}):} Under a single-declaration lossless contract, we validate public task accuracy, same-session ABBA progressions, $950\text{K}$-context decoding, TP4 energy reduction, TP8 pure-decode scaling, and why $100\%$ prefix caching cannot replace prefill--decode (PD) disaggregation under high churn.
  \item \textbf{Automated Dual-Loop Factory, Falsifications, and Co-Design (Sections~\ref{sec:factory}--\ref{sec:falsifications}):} We detail the complete 120-day exploration story---four-layer \emph{Sharinga} X-Ray, persistent-kernel baseline analysis, ruler calibration, \emph{Fenjue}'s resident-VMM crucible, and meta-level recursive self-improvement (RSI) velocity across six model families---archive six silicon-falsified dead ends, and distill hardware co-design recommendations.
\end{enumerate}

\paragraph{Notation \& Reading Guide.}
To keep terminology unambiguous: \emph{Inner / Outer Evolution} denotes our offline/resident development factory (Section~\ref{sec:factory}); \emph{DLoop} denotes lossless dual-round cyclic speculative drafting (up to $W{=}15$ in SGLang); \emph{Device Burst Graph} denotes our device-side CUDA Graph conditional execution node; and \emph{Recurrent-Depth Probe (Looped-DeepSeek-V4.1-Flash~\cite{loopeddeepseek2026})} denotes an open-source inward layer-recurrence adapter evaluated in Section~\ref{sec:falsifications}. Checkpoints are separated into frozen \emph{1017} (early weights) and \emph{1214} (updated compact weights), with platform ceilings written symbolically ($N_{\text{SM}}$, $B_{\text{peak}}$, $B_{\text{peer}}$, $C_{\text{L2}}$, $C_{\text{SMEM}}$, $P_{\text{TDP}}$, $F_{\max}$). Serving engineers can read Sections~\ref{sec:physics}--\ref{sec:eval} and~\ref{sec:falsifications} straight through; readers focused on observability and automated VMM evolution can jump to Section~\ref{sec:factory}.

% ============================================================================
\section{Silicon Physics of Sparse-MoE Serving}
\label{sec:physics}
% ============================================================================

Before modifying a single production kernel, four empirical physical laws govern what can---and cannot---speed up sparse-MoE decoding across single-stream and high-concurrency regimes.

\subsection{Three-Tier Physical Roofline and Latency Waterfall}
\label{sec:roofline}

Consider an eight-rank TP8 deployment of DeepSeek-V4.1-Flash with 40 sparse-MoE target layers (zero dense FFN blocks), 384 FP4 routed experts under top-6 routing, one FP8 shared expert, compressed sparse KV cache with sparse indexers and Engram hash lookups, plus three MTP draft layers. Let $W$ denote single-stream verification width and $M{=}\text{BS}{\times}W$ total verification rows. Under cyclic DLoop drafting, two rounds of seven micro-steps propose up to 14 draft slots ($W{=}15$ max in SGLang vs.\ $W{=}16$ in our Phase-II standalone Rust prototype), activating roughly $26$ unique routed experts per layer at W8 and $44$ at W16.

Summing irreducible per-rank HBM weight reads across target and draft layers grows monotonically with the active-expert union $U(W)$ from W8 to W16 (including Tensor-Core tile padding). Each step also incurs $N_{\text{sync}} = 93$ unavoidable peer synchronizations across main AllReduces, draft AllReduces, and inter-rank Markov draft-sampling broadcasts at calibrated peer-fabric latency. The Tier~0A serialized-stage physical lower bound is:
\begin{equation}
  t_{\text{Tier0A}} = \frac{\sum_i B_i^{\text{unique}}}{B_{\text{peak}}} + N_{\text{sync}}\cdot\text{RTT}_{\text{peer}} + \frac{B_{\text{comm}}}{B_{\text{peer}}}.
  \label{eq:tier0a}
\end{equation}
Evaluating Eq.~(\ref{eq:tier0a}) yields \textbf{$0.85$\,ms} (W8) and \textbf{$1.11$\,ms} (W16); accounting for sustained HBM efficiency, tile alignment, sparse KV reads, and MoE writeback yields Tier~0B (full roofline breakdown in Table~\ref{tab:roofline-waterfall}).

\begin{table}[t]
\centering
\caption{Three-tier TP8 physical lower-bound hierarchy (Part~A) and width-8 ($M{=}8$) latency waterfall from the Tier~0A floor ($849\,\mu\text{s}$) to our Phase-II PDL prototype (Rust TP8) 16K CUDA Graph reference ($2{,}550\,\mu\text{s}$, Part~B). Carrying the complete stack into vanilla SGLang TP8+EP1 reaches $2{,}274\,\mu\text{s}$ at W8 and $2{,}716\,\mu\text{s}$ at W15 ($\approx 2.80$\,ms equivalent W16) on isolated 23.4K graphs---surpassing standalone Rust's matched-width step walls ($2{,}526$/$2{,}531\,\mu\text{s}$ W8; $3{,}160$/$3{,}163\,\mu\text{s}$ W16) and sitting squarely inside the Tier~2 per-operator ceiling.}
\label{tab:roofline-waterfall}
\footnotesize
\renewcommand{\arraystretch}{1.12}
\setlength{\tabcolsep}{4.5pt}
\begin{tabularx}{\linewidth}{@{}L{4.8cm}rrrY@{}}
\toprule
\textbf{Tier / Waterfall Component} & \textbf{Width 8} & \textbf{Width 15--16} & \textbf{Share} & \textbf{Physical Definition / Reducibility} \\
 & \textbf{($M{=}8$)} & \textbf{($M{=}15$--$16$)} & \textbf{($M{=}8$)} & \\
\midrule
\multicolumn{5}{@{}l}{\textit{Part A: Three-Tier Lower Bounds ($B_{\text{peak}}$ Peak / $0.90\,B_{\text{peak}}$ Sustained HBM, $B_{\text{peer}}$ Peer Fabric, 93 Syncs/Step)}} \\
\addlinespace[1.5pt]
Tier 0A: Serialized physical floor ($B_{\text{peak}}$) & $0.85$\,ms ($849\,\mu\text{s}$) & $1.11$\,ms ($1{,}112\,\mu\text{s}$) & 33.3\% & Irreducible unique HBM weights + 93 peer syncs \\
\hspace{0.8em}\textit{Tier 0A at $0.90\,B_{\text{peak}}$ + tile alignment} & \textit{$0.94$\,ms ($939\,\mu\text{s}$)} & \textit{$1.24$\,ms ($1{,}242\,\mu\text{s}$)} & \textit{36.8\%} & Sustained $0.90\,B_{\text{peak}}$ + Tensor-Core tile alignment \\
Tier 0B: Conservative per-layer floor & $1.11$\,ms ($1{,}114\,\mu\text{s}$) & $1.48$\,ms ($1{,}477\,\mu\text{s}$) & --- & Adds 38L sparse KV, 8L Indexer/TopK, MoE writeback \\
Tier 1: Persistent MegaKernel arch.\ limit & $1.65$--$1.85$\,ms & $2.15$--$2.35$\,ms & --- & Hypothetical 40L cross-op fusion (falsified on silicon) \\
Tier 2: Per-op CUDA Graph ceiling & $2.25$--$2.40$\,ms & $2.75$--$2.95$\,ms & --- & Preserves $\sim$10 kernels/L; SGLang hits $2.274$\,ms (W8) / $2.716$\,ms (W15; $\approx 2.80$\,ms eq.\ W16) \\
\midrule
\multicolumn{5}{@{}l}{\textit{Part B: Full-Step Width-8 Waterfall ($849\,\mu\text{s} \to 2{,}550\,\mu\text{s}$, Gap $+1{,}701\,\mu\text{s}$; visual summary in Figure~\ref{fig:roofline})}} \\
\addlinespace[1.5pt]
Baseline: Tier 0A physical floor & $849\,\mu\text{s}$ & --- & 33.3\% & Irreducible HBM + peer-synchronization lower bound \\
1. Practical HBM ($0.90\,B_{\text{peak}}$) + tile pad & $+90\,\mu\text{s}$ & --- & 3.5\% & Mostly fixed (Tensor-Core tile alignment) \\
2. 450+ serial hops / spread / drain & $+420\,\mu\text{s}$ & --- & 16.5\% & Hardware PDL ($0.726\,\mu\text{s}$/hop) beats software barriers \\
3. 200 small dense GEMMs (4--9\,MB) & $+510\,\mu\text{s}$ & --- & 20.0\% & Partially reducible via 2-CTA/SM + panel fusion \\
4. MoE gate-up/down + shared-expert tail & $+260\,\mu\text{s}$ & --- & 10.2\% & Partially reducible (shared-first, sentinels, spin cleanup) \\
5. 38L sparse attn + Idx/Comp/Engram & $+200\,\mu\text{s}$ & --- & 7.8\% & Partially reducible (2-CTA/SM sparse attn, 2-wide FMA, async) \\
6. 3L draft + peer poll/verify tail & $+221\,\mu\text{s}$ & --- & 8.7\% & Draft $+162\,\mu\text{s}$ ($\to 208$--$212\,\mu\text{s}$ lock-free) + comm $+59\,\mu\text{s}$ (HW multicast) \\
\addlinespace[1.5pt]
\textbf{Phase-II PDL Prototype (16K Rust)} & $\mathbf{2{,}550\,\mu\text{s}}$ & $\mathbf{3{,}198\,\mu\text{s}}$ & 100.0\% & Surpassed by vanilla SGLang 23.4K: $2{,}274\,\mu\text{s}$ (W8) / $2{,}716\,\mu\text{s}$ (W15; $\approx 2.80$\,ms eq.\ W16) \\
\bottomrule
\end{tabularx}
\end{table}

\begin{figure}[tbp]
  \centering
  \includeorplaceholder{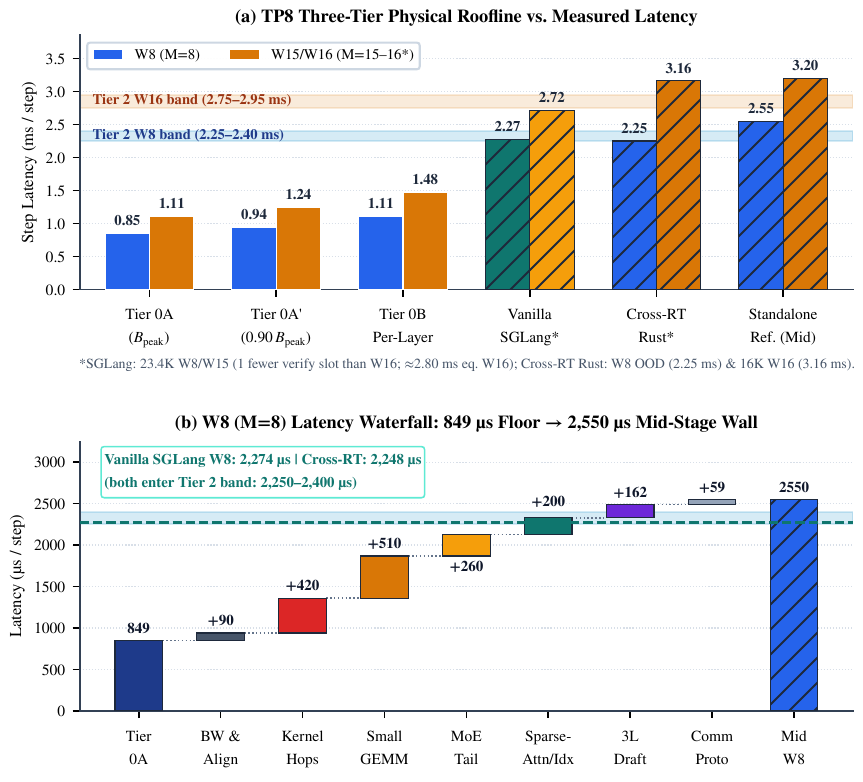}{0.96\linewidth}{Three-Tier Physical Roofline and Width-8 Latency Waterfall}
  \caption{TP8 three-tier physical roofline and width-8 latency waterfall (Table~\ref{tab:roofline-waterfall}). Nearly $37\%$ of the Phase-II Rust prototype's $2.55$\,ms graph wall sits in serial kernel hops and small dense GEMMs. Vanilla SGLang reaches $2.27$\,ms at W8 and $2.72$\,ms at W15 on isolated graphs, surpassing standalone Rust outright and landing inside the Tier~2 per-operator floor.}
  \label{fig:roofline}
\end{figure}

Per-layer global-timer subtraction reconciles this $0.85$\,ms floor with our Phase-II prototype's $2.55$\,ms graph wall (Table~\ref{tab:roofline-waterfall} and Figure~\ref{fig:roofline}): nearly $37\%$ of wall time stems from 450+ serial kernel hops and 200 small dense projections governed by CTA launch spread, cluster reductions, and epilogue drain rather than peak bandwidth. Preserving per-operator CUDA Graph structure ($\sim 10$ kernels/layer) sets the Tier~2 incremental ceiling at \textbf{$2.25$--$2.40$\,ms} (W8) and \textbf{$2.75$--$2.95$\,ms} (W16). Pairing this waterfall with width-weighted step modeling,
\begin{equation}
  \text{ms/step} = \sum_{w \in \{4,8,12,15\}} p_w t_w, \qquad \text{tok/s} = \frac{1000\,\mathbb{E}[C]}{\text{ms/step}},
  \label{eq:weighted-step}
\end{equation}
where $p_w$ is the fraction of decode steps routed to width $w$ and $t_w$ is isolated latency at width $w$, separates true latency compression from shifts along the width--acceptance Pareto frontier.

\subsection{Active-Expert Union Tax and SM-Wave Quantization}
\label{sec:moe-union}

\begin{figure}[tbp]
  \centering
  \includeorplaceholder{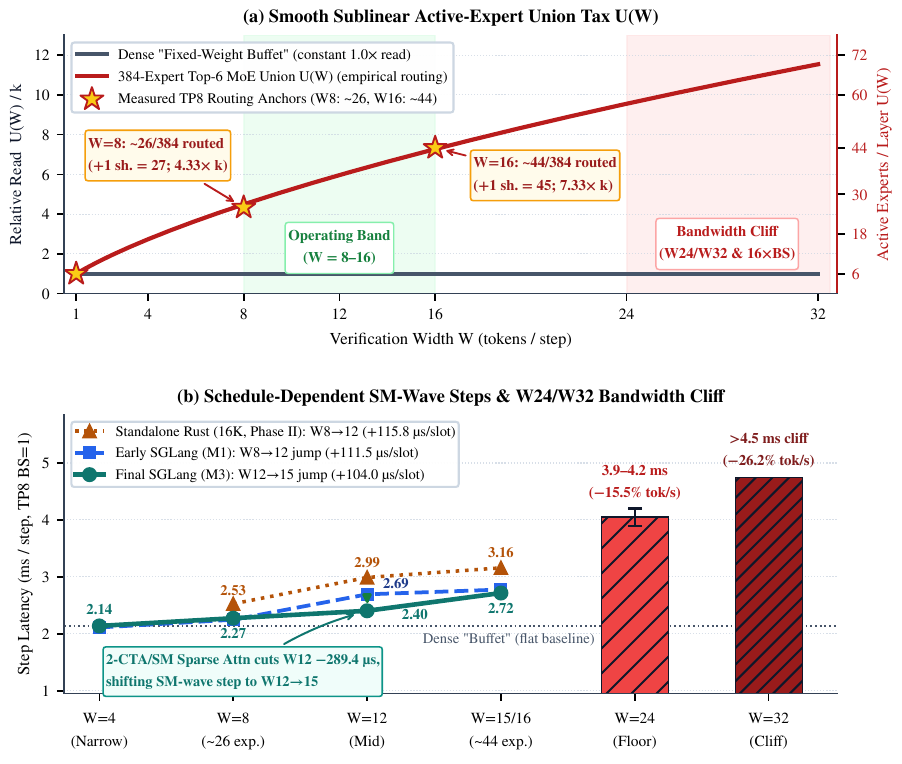}{0.96\linewidth}{Dense Fixed-Weight Buffet vs. 384-Expert MoE Active-Expert Union and SM-Wave Quantization Steps}
  \caption{Sparse-MoE verification cost splits into smooth expert-union growth and schedule-dependent SM-wave steps. (a)~Unlike fixed-weight dense verification, 384-expert top-6 MoE expands active experts smoothly from $\sim 26$ (W8) to $\sim 44$ (W16), driving wider blocks into bandwidth walls. (b)~Measured TP8 single-stream curves: final SGLang M3 cuts W12 by $\sim 289\,\mu\text{s}$ via 2-CTA/SM sparse attention, shifting the SM-wave step outward from $\mathrm{W8}{\to}\mathrm{W12}$ to $\mathrm{W12}{\to}\mathrm{W15}$.}
  \label{fig:dense-vs-moe}
\end{figure}

Widening speculative verification behaves fundamentally differently on sparse MoE models than on dense transformers. On a dense model, verifying wider blocks reads identical weights from HBM---an ``all-you-can-eat buffet'' until compute saturates. On our 384-expert top-6 MoE model, silicon measurements expose \textbf{two distinct components} superimposed on $t_{\text{step}}(W)$ (Figure~\ref{fig:dense-vs-moe}):
\begin{enumerate}
  \item \textbf{Smooth Sublinear Active-Expert Union Tax $U(W)$ (Model-Inherent):} Each extra verified token activates partially distinct experts, expanding the unique routed expert union smoothly from $6$ (single token) to $\sim 26$ (W8) and $\sim 44$ (W16). On our controlled Phase-II prototype curve, this adds $\sim 79\,\mu\text{s}$/slot on average and drives wider blocks (W24--W32) into unprofitable $\sim 4{+}$\,ms bandwidth walls, while multi-stream batches saturate $>300/384$ experts by $\text{BS}{=}32$--$64$. This runtime-invariant tax caps single-stream cyclic drafting at width 15--16 and makes budget-conserving slot donation beat unconditional budget doubling at medium concurrency.
  \item \textbf{Discrete SM-Wave Quantization Steps (Schedule-Dependent):} Superimposed on $U(W)$ are discrete jumps whenever an operator grid spills onto an extra SM wave. On both the Phase-II prototype and early SGLang M1, the wave step lands on $\mathrm{W8}{\to}\mathrm{W12}$ ($\sim 112$--$116\,\mu\text{s}$/slot vs.\ $\sim 28$--$42\,\mu\text{s}$/slot beyond W12). Once final SGLang M3 restored 2-CTA/SM occupancy in sparse attention and cut W12 by $\sim 289\,\mu\text{s}$, the step shifted outward to $\mathrm{W12}{\to}\mathrm{W15}$ ($\sim 104\,\mu\text{s}$/slot), leaving $\mathrm{W8}{\to}\mathrm{W12}$ cheap at $\sim 32\,\mu\text{s}$/slot (Figure~\ref{fig:dense-vs-moe}(b)). Optimal width routing must therefore re-measure $t_w$ directly on every new kernel schedule.
\end{enumerate}

\subsection{The Critical-Path Pricing Law}
\label{sec:pricing-law}

A pervasive GPU optimization trap is mistaking profiler \emph{share} for wall-clock \emph{price}. Controlled deletion experiments on real silicon falsified this intuition sharply: deleting a spin loop responsible for \textbf{$30.3\%$ of dynamic instructions} recovered only \textbf{$2.4\%$ of wall-clock latency} (conversion ratio $0.08$). Worse, rewriting a barrier responsible for \textbf{$43.4\%$ of stall-rate excess} \emph{regressed} wall time by \textbf{$+0.61\,\mu\text{s}$} because perturbing its schedule delayed a downstream critical-path producer. We summarize this boundary as the \textbf{Critical-Path Pricing Law}: \emph{on a massively parallel GPU with overlapping memory, tensor, and warp-specialized pipelines, off-critical-path share has zero marginal wall-clock value; silicon pays strictly for shortening the latest-arriving dependency chain.}

\subsection{Constant-\texorpdfstring{$P_{\text{TDP}}$}{PTDP} Power-Wall Reversal}
\label{sec:power-law}

At high concurrency ($\text{BS}{=}32$--$64$ on TP4), GPUs pin continuously above $99\%\,P_{\text{TDP}}$, throttling SM clocks to $0.94$--$0.98\,F_{\max}$ ($>600\,\mu\text{s}$/step tax). Under sustained TDP saturation, full-clock microbenchmark winners routinely invert into multi-GPU regressions. Because per-step energy is $E = P\cdot t_{\text{iso-clk}}$, a modest iso-clock latency cut ($\Delta t_{\text{iso-clk}} < 0$) lowers total energy only if its fractional power rise is smaller than its fractional time drop. When average package power is pinned at $P_{\text{TDP}}$, wall-clock step time obeys:
\begin{equation}
  t_{\text{step}} = \frac{E}{P_{\text{TDP}}}, \qquad \Delta t_{\text{step}} < 0 \iff \Delta E < 0 \iff \eta_P \triangleq \frac{\Delta P / P}{-\Delta t_{\text{iso-clk}} / t_{\text{iso-clk}}} < 1.
  \label{eq:tdp-reversal}
\end{equation}
Any transformation buying an iso-clock speedup via higher power density ($\eta_P > 1$) forces deeper clock throttling and slows wall time. Winning at high concurrency therefore requires \emph{saving joules to buy clock}---an energy-first law directly driving the batch-gated cutoff rules in our unified engine below.

% ============================================================================
\section{Unified Lossless Engine atop Vanilla SGLang}
\label{sec:engine}
% ============================================================================

Conventional serving wisdom holds that general-purpose Python/CUDA frameworks cannot match bare-metal single-stream runtimes at $\text{BS}{=}1$. Directly atop vanilla upstream SGLang~\cite{zheng2024sglang}, our unified engine surpasses our early standalone Rust PDL prototype outright in single-stream isolated graph latency while scaling monotonically through $\text{BS}{=}64$ and $1\text{M}$ context in a single production serving stack.

\subsection{40-Layer Hardware PDL Relays and Three Co-Residency Field Rules}
\label{sec:pdl-rules}

\begin{figure}[tbp]
  \centering
  \includeorplaceholder{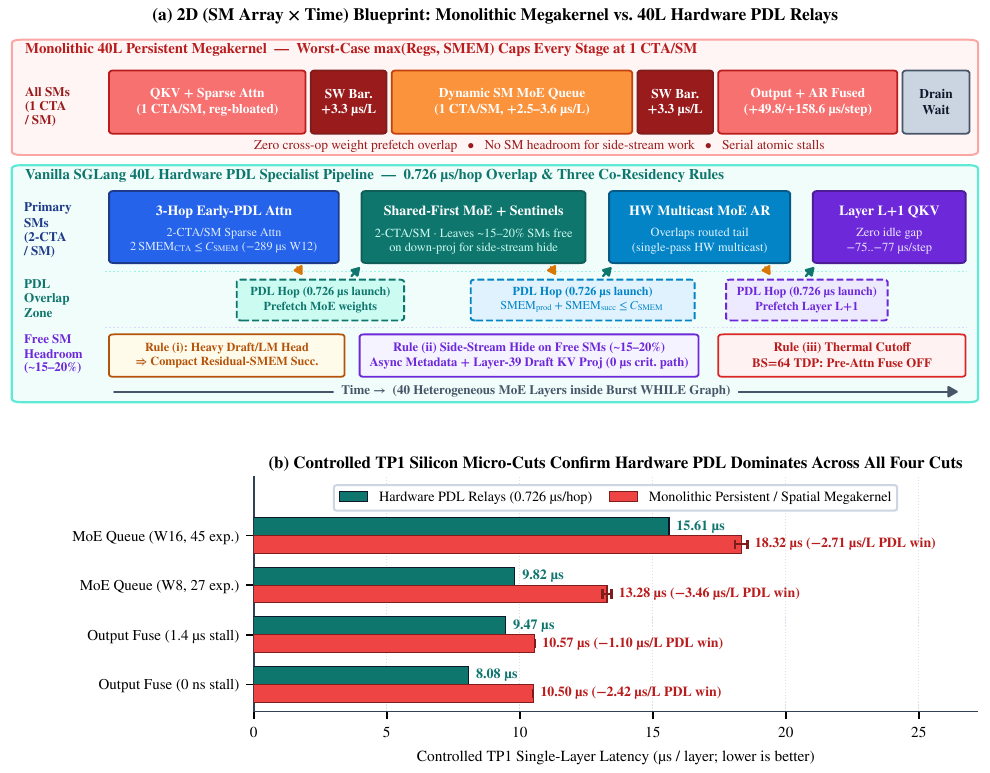}{0.98\linewidth}{40-Layer MoE Hardware PDL Co-Residency Blueprint and TP1 Micro-Cuts}
  \caption{Hardware PDL specialist pipeline vs.\ monolithic persistent megakernels. (a)~Two-dimensional ($\text{SM}\times\text{time}$) layer blueprint showing $0.73\,\mu\text{s}$ PDL hops overlapping epilogue drain with weight prefetch under SMEM co-residency ($\text{SMEM}_{\text{prod}}+\text{SMEM}_{\text{succ}}\le C_{\text{SMEM}}$) while leaving $\sim 15\%$--$20\%$ of SMs free to hide side-stream work. (b)~Controlled single-GPU micro-cuts (Table~\ref{tab:falsifications}) confirming hardware PDL outperforms spatial output fusion and dynamic MoE queues across every cut.}
  \label{fig:pdl-pipeline}
\end{figure}

Monolithic persistent megakernels attempt to amortize launch overhead across 40 layers, yet worst-case register and shared-memory footprints force 1-CTA/SM occupancy across every operator. Inspired by the publicly described hardware-PDL specialist-kernel handoff paradigm~\cite{baseten2026ultrafast}, we independently implement and chain right-sized specialist kernels from scratch atop upstream open-source SGLang (Apache-2.0) inside a CUDA Graph via hardware \textbf{Programmatic Dependent Launch (PDL)} (Figure~\ref{fig:pdl-pipeline}). Measured at \textbf{$0.73\,\mu\text{s}$/hop} median uninstrumented latency, hardware PDL fires each successor as soon as primary outputs complete, overlapping epilogue drain with next-layer weight prefetch while preserving 2-CTA/SM geometry.

Enabling PDL naively across heterogeneous MoE layers often yields zero speedup because hardware silently serializes launches when SMEM partitions collide. Harvesting three disjoint PDL wins inside vanilla SGLang---attention Early-PDL, sparse-indexer PDL, and draft collective chaining, totaling \textbf{$\sim 75\,\mu\text{s}$/step} at $\text{BS}{=}1$---required three production field rules:
\begin{enumerate}[label=(\roman*)]
  \item \textbf{SMEM Co-Residency Cap ($\text{SMEM}_{\text{prod}}+\text{SMEM}_{\text{succ}} \le C_{\text{SMEM}}$):} Hardware cannot co-schedule a successor CTA on an SM until the predecessor releases its SMEM partition. Heavy 2-CTA producers such as the draft and LM heads consume nearly all of $C_{\text{SMEM}}$, leaving only a thin residual partition; any directly chained successor must stay within a compact residual SMEM footprint or PDL silently serializes.
  \item \textbf{2-CTA/SM Residency and Side-Stream SM Headroom:} Saturating all $N_{\text{SM}}$ SMs at 1-CTA/SM---or forcing global 40-layer Cluster-8 across all operators (fragmenting GPCs, whereas localized Cluster-8 on sparse attention wins) or fusing output projection with AllReduce (halving SM occupancy)---starves successor overlap. Tightening sparse attention so two CTAs fit concurrently within $C_{\text{SMEM}}$ restores 2-CTA/SM ($\sim 289\,\mu\text{s}$ saved at W12), while leaving $\sim 15\%$--$20\%$ of SMs free on MoE down-projection hides side-stream metadata, asynchronous hashing, and final-layer draft KV projection completely off the critical path.
  \item \textbf{Thermal-Regime Cutoff:} Critical-path PDL wins cleanly at launch-bound $\text{BS}{=}1$, whereas keeping pre-attention fusion active under constant-$P_{\text{TDP}}$ $\text{BS}{=}64$ raises power density ($\eta_P > 1$, Eq.~(\ref{eq:tdp-reversal})) and regresses step time (Table~\ref{tab:falsifications}), requiring automatic batch-gated cutoff.
\end{enumerate}

\subsection{Device Burst Graph, Five-Branch Width Routing, and Frozen-Backbone DLoop}
\label{sec:burst-dloop}

Standard CUDA-Graph serving replays one decode step per host Python call. Our \textbf{Device Burst Graph} instead wraps up to $K{\le}64$ consecutive draft+verify steps inside a single device-side CUDA Graph Conditional \texttt{WHILE} node, eliminating per-step CPU dispatch overhead and driving host tail steps to zero (saving $\sim 65$--$85\,\mu\text{s}$/step). The burst horizon $K$ is a runtime-configurable knob balancing interactive SSE chunk granularity against host overhead on long-output workloads.

Guided by Section~\ref{sec:moe-union}, this Device Burst Graph captures five graph branches: four verification widths (W4, W8, W12, and W15---$1{+}14$ slots) plus the three-layer draft (Figure~\ref{fig:sglang-bs1-scaling}(a)). Restoring 2-CTA/SM sparse attention in M3 trades a small overhead on narrow widths for a massive W12 cut ($\sim 289\,\mu\text{s}$), shifting the SM-wave step to $\mathrm{W12}{\to}\mathrm{W15}$ and cutting matched-acceptance Fixed8k step time by $10\%$. Directly atop vanilla upstream SGLang, M3 thus surpasses our Phase-II standalone Rust PDL prototype outright in isolated 23.4K graph latency---\textbf{$10\%$ faster at matched W8 ($2.27$ vs.\ $2.53$\,ms) and $\sim 0.35$\,ms net faster at W15 vs.\ W16} (Table~\ref{tab:roofline-waterfall})---while scaling monotonically through $\text{BS}{=}64$ and $1\text{M}$ context in one production stack.

Building on DSpark~\cite{dspark2026} and Gu et al.'s DLoop~\cite{dloop2026}, each cyclic round steps the three-layer MTP draft head across seven micro-steps; feeding round-1 hidden states into round-2 proposes up to $14$ draft slots. Before target verification, a tiny cost-weighted L-BFGS confidence head---fused into post-draft gating at zero extra launch overhead---routes each step to the optimal width in $\{W4, W8, W12, W15\}$ under lossless Block Verification~\cite{sun2024block}. All 40 base layers remain strictly frozen ($\Delta\text{NLL}{=}0.0$), loading only an additive draft overlay and a compact confidence head. Whenever kernel improvements shift an SM-wave knee, L-BFGS cost weights recalibrate $p_w$ automatically.

\subsection{Exact Pigeonhole \texttt{BlockAmax-Skip} and All-BS Regime-Gated Dispatch}
\label{sec:allbs-dispatch}

Dedicating an eight-GPU node exclusively to single-stream decoding incurs an order-of-magnitude per-rank throughput-density cliff (reported $40$--$70\times$ in large-EP deployment comparisons) that pays off only when interactive latency SLAs or RL straggler elimination dominate cluster cost. Unifying $\text{BS}{=}1{\to}64$ and $1\text{M}$ context in one engine requires two mechanisms shown in Figure~\ref{fig:blockamax-allbs}:

\begin{figure}[tbp]
  \centering
  \includeorplaceholder{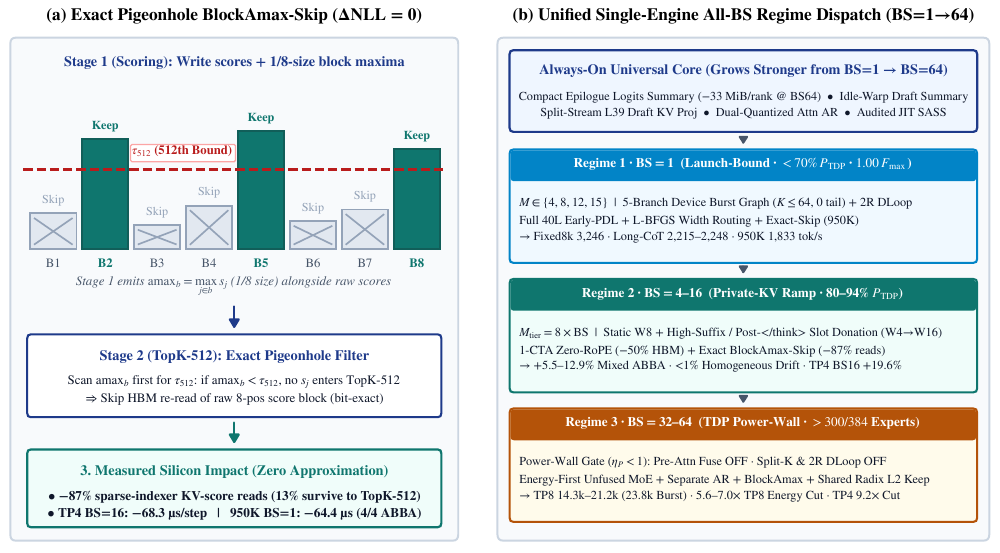}{0.98\linewidth}{Exact Pigeonhole BlockAmax-Skip Mechanism and Unified All-BS Regime-Gated Dispatch}
  \caption{Long-context pruning and All-BS regime dispatch inside one vanilla SGLang engine. (a)~\textbf{Exact Pigeonhole BlockAmax-Skip:} Stage~1 writes per-position scores alongside a $1/8$-size block-maxima array $\mathrm{amax}_b$; Stage~2 scans $\mathrm{amax}_b$ first to establish $\tau_{512}$ and skips HBM re-reads of every 8-position block below $\tau_{512}$ ($\Delta\text{NLL}{=}0.0$), cutting $87\%$ of score re-reads. (b)~\textbf{All-BS Dispatch:} an always-on universal core pairs with batch-gated transitions across launch-bound, private-KV, and constant-$P_{\text{TDP}}$ regimes.}
  \label{fig:blockamax-allbs}
\end{figure}

\begin{itemize}
  \item \textbf{Exact Pigeonhole BlockAmax-Skip TopK-512 ($\Delta\text{NLL}{=}0.0$):} Sparse KV indexing executes in two HBM-bound stages: Stage~1 computes per-position indexer scores $s_j$, and Stage~2 selects the TopK-512 KV blocks from those scores. By having Stage~1 emit a $1/8$-size scalar block-maximum array $\mathrm{amax}_b = \max_{j \in b} s_j$ per eight-position block alongside the raw scores, Stage~2 scans only $\mathrm{amax}_b$ first to establish the 512th lower bound $\tau_{512}$---since the top-512 block maxima already guarantee at least 512 raw positions with score $\ge \tau_{512}$---and then skips HBM re-reads of every raw block with $\mathrm{amax}_b < \tau_{512}$ bit-exactly. On silicon, \texttt{BlockAmax-Skip} eliminates \textbf{$87\%$ of Stage-2 sparse-indexer KV-score HBM reads}, saving $\sim 64$--$68\,\mu\text{s}$/step across high-concurrency and $950\text{K}$ regimes (Tables~\ref{tab:sglang-bs1-dloop}--\ref{tab:sglang-tp4}).
  \item \textbf{Always-On Universal Core vs.\ Three Batch-Gated Regimes:} Four architectural wins grow \emph{more} valuable from $\text{BS}{=}1$ to $\text{BS}{=}64$: epilogue logits summaries (saving $33$\,MiB/rank reads at $\text{BS}{=}64$), idle-warp draft summaries, split-stream final-layer draft KV projection, and dual-quantized attention AllReduce emitting BF16, MXFP8, and scales in one pass. Conversely, batch-gated dispatch transitions automatically across three regimes: (1)~single-stream serving runs five-width Device Burst Graphs, dual-round DLoop, and full Early-PDL; (2)~medium concurrency ($\text{BS}{=}4$--$16$) transitions to static W8 with high-suffix / post-\texttt{</think>} gated slot donation (blocking low-suffix streams), single-CTA Zero-RoPE KV prep, and \texttt{BlockAmax-Skip}; and (3)~high concurrency ($\text{BS}{=}32$--$64$) activates the constant-$P_{\text{TDP}}$ gate ($\eta_P < 1$), disabling pre-attention fusion, Split-K GEMMs, and whole-batch DLoop in favor of energy-first unfused MoE, separate AllReduce, \texttt{BlockAmax-Skip}, and L2 preservation of the shared Radix prefix.
\end{itemize}

\subsection{Four Hardware-General Design Principles and Zero-Intrusion Implementation}
\label{sec:principles-impl}

Closing the gap from our initial W16-DLoop port M0 to our unified All-BS 1M engine ($\sim 3.24 \to 2.75$\,ms Fixed8k) rests on four portable principles: (1)~\emph{preserve 2-CTA/SM residency and $\sim 15\%$--$20\%$ free SMs for side-stream hiding}; (2)~\emph{piggyback tiny summaries onto existing passes and idle warps} (dual-quantized collectives, shared-first MoE tile sentinels for hardware multicast, and compact epilogue/draft summaries); (3)~\emph{eliminate host tail steps ($K{\le}64$ Burst horizon) and key capture-time state by row count} to prevent duplicate projections; and (4)~\emph{apply fail-closed post-capture SASS scheduling strictly to our own self-compiled JIT CUDA kernels only after C++ structure converges}, hot-swapping statically audited targets (zero audit violations, cold-L2 0-ULP parity, never modifying third-party or vendor library binaries) into captured graph nodes.

\paragraph{Zero-Intrusion Implementation and License Hygiene.}
The entire $\text{BS}{=}1{\to}64$ and $1\text{M}$-context FP4-KV engine ships as additive, default-off JIT CUDA extensions atop Apache-2.0 vanilla upstream SGLang~\cite{zheng2024sglang} with zero edits to pre-existing upstream operator headers and zero base-layer weight edits (disabling the Python dispatch hooks restores stock SGLang bit-for-bit). Packing FFI arguments into compact CPU metadata views keeps JIT compilation to seconds; all evaluated external frameworks and diagnostic tools were used strictly in accordance with their upstream licenses.

% ============================================================================
\section{Evaluation: Single-Stream, 950K Context, Multi-BS, and PD Disaggregation}
\label{sec:eval}
% ============================================================================

\subsection{Unified Platform, Reporting Protocol, and Lossless Contract}
\label{sec:protocol}

We declare our experimental platform, reporting discipline, and lossless numerical contract once here rather than repeating disclaimers across tables:
\begin{itemize}
  \item \textbf{Platform Contract:} Under our hardware-anonymization policy, platform ceilings are reported symbolically on modern eight-GPU datacenter nodes with low-precision tensor cores and hardware kernel chaining ($N_{\text{SM}}$, $B_{\text{peak}}$, $B_{\text{peer}}$, $C_{\text{L2}}$, $C_{\text{SMEM}}$, $P_{\text{TDP}}$, $F_{\max}$).
  \item \textbf{Four Reporting Rules:} \emph{Zero cohort mixing} (formal speedups compare matched configs, engines, prompts, and sampling, $T{=}1.0$ unless noted); \emph{tier separation} (public suites HumanEval~\cite{chen2021humaneval}, GSM8K~\cite{cobbe2021gsm8k}, and Spec-Bench~\cite{xia2024specbench} stay separate from Fixed8k, natural-EOS reasoning, and $950\text{K}$ runs); \emph{uninstrumented verdicts} (CUPTI/profilers/NVBit diagnose offline only, while timing verdicts come exclusively from clean production or same-session ABBA runs); and \emph{clean segments} (pure-decode throughput excludes prefill and measures strictly inside the simultaneous full-concurrency window).
  \item \textbf{Lossless Numerical Contract:} Every release modifies 0/40 base layers ($\Delta\text{NLL}{=}0.0$ under \texttt{--score}), passes greedy trajectory parity, fixed-shape cold-L2 0-ULP CUDAGraph parity, zero \texttt{memcheck}/\texttt{synccheck} errors, and zero SASS audit violations. Across dynamic verification width switches, shape-dependent GEMM reduction order~\cite{llm42_2026,heal2026} induces total variation $\sim 5 \times 10^{-6}$ with zero argmax change.
\end{itemize}

\noindent\textbf{Evaluation-Cohort Quick Map.} Because two frozen checkpoints arrived across the campaign---\emph{1017} (early weights) and \emph{1214} (updated compact weights)---each table evaluates one self-contained cohort and should not be cross-compared directly: Table~\ref{tab:sglang-bs1-dloop} covers TP8 $\text{BS}{=}1$ (1017 public quality and M0$\to$M3 ABBA progression where M0 is our initial W16-DLoop port rather than non-DLoop stock SGLang; 1214 unified 1M and $950\text{K}$ releases); Table~\ref{tab:sglang-tp4} covers TP4 $\text{BS}{=}1{\to}64$ on 1017 with a shared Radix prefix ($W{=}6$, TDP-saturated); and Table~\ref{tab:sglang-tp8-pure-decode} covers TP8 $\text{BS}{=}1{\to}64$ pure decode on 1214 with unshared chat/code prompts ($W{=}8$, unthrottled).

\subsection{Single-Stream (\texorpdfstring{$\text{BS}{=}1$}{BS=1}) Frontier and \texorpdfstring{$950\text{K}$}{950K}-Context Validation}
\label{sec:bs1-eval}

Table~\ref{tab:sglang-bs1-dloop} (plotted in Figure~\ref{fig:hero}(c)) unites public task accuracy, controlled ABBA progression, and unified 1214 production releases on vanilla SGLang TP8+EP1.

\begin{table}[t]
\centering
\caption{Single-stream ($\text{BS}{=}1$) lossless evaluation on vanilla SGLang TP8+EP1 (Section~\ref{sec:protocol}; 0/40 base layers touched, $\Delta\text{NLL}{=}0.0$). Panel~A verifies 484-problem public quality (1017); Panel~B tracks $4\times$ ABBA progression from the initial W16-DLoop port (\textbf{M0}, not unmodified stock SGLang) to \textbf{M3} on Fixed8k ($23.4\text{K}{+}8\text{K}$, \texttt{ignore\_eos}); Panel~C reports unified All-BS 1M (1214) production runs including $950\text{K}$ context (server \texttt{request\_end}).}
\label{tab:sglang-bs1-dloop}
\scriptsize
\renewcommand{\arraystretch}{1.04}
\setlength{\tabcolsep}{3.2pt}
\begin{tabularx}{\linewidth}{@{}L{4.05cm}rrR{2.45cm}R{2.25cm}Y@{}}
\toprule
\multicolumn{6}{@{}l}{\textbf{Panel A: 484-Problem Public Production Serving Suite (Vanilla SGLang TP8+EP1, 1017, BS=1, Natural EOS)\textsuperscript{a}}} \\
\midrule
\textbf{Benchmark (Subset)} & \textbf{$N$} & \textbf{Temp /} & \textbf{Mean Decode} & \textbf{Median} & \textbf{Task Quality \& TTFT p50} \\
 & & \textbf{Think} & \textbf{(tok/s)} & \textbf{(tok/s)} & \\
\midrule
Spec-Bench~\cite{xia2024specbench} (6 Domains $\times 20$) & 120 & $1.0$/Off & 1,089.5--1,947.7 & 1,054.2--1,940.3 & TTFT p50: $26.4$--$194.8$\,ms \\
HumanEval~\cite{chen2021humaneval} (Full Suite)             & 164 & $0.0$/Off & \textbf{2,330.2} & 2,233.8 & \textbf{pass@1 = 94.51\%} (155/164), $32.1$\,ms \\
GSM8K~\cite{cobbe2021gsm8k} (Standard Test Prefix)          & 200 & $0.0$/Off & \textbf{1,545.0} & 1,533.9 & \textbf{Acc = 98.0\%} (196/200), $26.4$\,ms \\
\midrule
\multicolumn{6}{@{}l}{\textbf{Panel B: M0 (Initial W16-DLoop Port) $\to$ M3 Same-Window $4\times$ ABBA Progression (1017, 23.4K Fixed8k, $T{=}1.0$, thinking=Off, \texttt{ignore\_eos})\textsuperscript{b}}} \\
\midrule
\textbf{Resident SGLang Milestone} & \textbf{Warm Iter} & \textbf{Accept} & \textbf{Warm (Peak)} & \textbf{Tail Steps} & \textbf{Net Delta vs.\ M0 Initial Port} \\
 & & & \textbf{(tok/s)} & & \\
\midrule
M0 Initial Port ($4\times$ ABBA ctrl)   & $3.2434$\,ms & 8.763 & 2,713.1 (2,853.8) & 0--10 & Initial W16-DLoop port (not stock SGLang) \\
M1 Milestone ($4\times$ ABBA mean)      & $2.976$/$2.934$\,ms & 8.980 & 3,031.8 / 3,007.7 & 0 & $-267$ to $-309\,\mu\text{s}$/step, $+319$\,tok/s \\
M2 (Dynamic Width Trimming)             & $2.8811$\,ms & 8.826 & 3,082.4 (3,131.2) & 0 & $-362\,\mu\text{s}$/step \\
M3 Latency-Opt                          & \textbf{2.7819\,ms} & 8.235 & 2,946.8 (2,980.4) & 0 & \textbf{$-461.5\,\mu\text{s}$ ($-14.2\%$)}, $-6.0\%$ routing shift\textsuperscript{b} \\
M3 Throughput-Opt                       & $2.9125$\,ms & 8.968 & \textbf{3,117.7} (3,209.7) & 0 & $-330.9\,\mu\text{s}$ ($-10.2\%$), \textbf{$+14.9\%$ tok/s} \\
\midrule
\multicolumn{6}{@{}l}{\textbf{Panel C: Production Unified All-BS 1M Release (1214, $T{=}1.0, \text{top\_p}{=}1.0$, $\Delta\text{NLL}{=}0.0$, 0/40 Base Edits)\textsuperscript{c}}} \\
\midrule
\textbf{Workload} & \textbf{Iter (ms)} & \textbf{Accept} & \textbf{Primary Lossless} & \textbf{Segment / Peak} & \textbf{Configuration \& Contract} \\
\textbf{(Vanilla SGLang 1214)} & & & \textbf{(tok/s)} & & \\
\midrule
Fixed8k ($23.4\text{K}{\to}31.6\text{K}$)  & \textbf{2.753} & 8.943 & \textbf{3,245.6} (3-rep med) & 3,248.6 (peak) & thinking=Off, \texttt{ignore\_eos}, audited SASS \\
Long-CoT natural case (1$\times$2 seeds)  & $2.520$/$2.513$ (s0/s1) & 5.58/5.65 & \textbf{2,215.1 / 2,247.6} (EOS) & 2,826.5 / 3,334.4 ans\textsuperscript{d} & thinking=On, natural EOS; thk $1{,}916.0$/$1{,}937.4$ \\
Web-Dev 16K (natural EOS)                 & $2.426$ & 4.294 & \textbf{1,769.7} (full EOS) & --- & thinking=On, 16K prompt natural run \\
HTML 2K                                   & $2.578$ & 6.52 & \textbf{2,528.0} & 2,593.2 (peak) & thinking=Off, 2,048-tok fixed decode \\
Short-Context 2K Probe                    & $2.476$ & 5.31 & \textbf{2,125.0} & 2,153.9 (peak) & thinking=Off, 1,024-tok fixed decode \\
950K Ctx ($\text{BS}{=}1$, 1M FP4-KV)     & \textbf{2.793} & 5.134 & \textbf{1,832.9} (warm prod) & ABBA $-64.4\,\mu\text{s}$ (4/4) & thinking=Off, 948K$\to$1K, $1\text{M}$ exact-skip, $\Delta\text{NLL}{=}0.0$ \\
\bottomrule
\end{tabularx}
\tablenote{%
\textsuperscript{a}Panel~A HumanEval (1017, $T{=}0.0$, natural EOS, mean $107$ tok) uses a distinct protocol from Table~\ref{tab:sglang-tp8-pure-decode} $\text{BS}{=}1$ (1214, $T{=}1.0$, fixed $2{,}048$-tok).\par
\textsuperscript{b}23.4K isolated graphs: W4 $2{,}138.0$, W8 $2{,}274.3$ ($-251.7\,\mu\text{s}$ vs.\ Phase-II Rust TP8 $2{,}526$), W12 $2{,}403.6$, W15 $2{,}715.7$ ($-444.4\,\mu\text{s}$ raw vs.\ Phase-II Rust W16 $3{,}160$, $\sim 340$--$364\,\mu\text{s}$ net after $\sim 80$--$104\,\mu\text{s}$ 1-slot union delta), 3L Draft $212.4\,\mu\text{s}$. M3 Latency-Opt's $-6.0\%$ acceptance shift ($8.763{\to}8.235$, $2.7819$\,ms; dual-window min $2.7627$\,ms) reflects stricter width thresholds, not distribution drift ($\Delta\text{NLL}{=}0.0$).\par
\textsuperscript{c}Fixed8k: $23{,}388$-tok prefix $+8{,}192$-tok decode ($T{=}1.0$, Off). $950\text{K}$ ($947{,}996{+}1{,}024$ tok, $T{=}1.0$, Off): warm prod $1{,}832.9$\,tok/s ($2.793$\,ms); independent $4\times$ ABBA ($8$ seeds$\times 2$ legs/arm) confirms exact-skip cuts $-64.4\,\mu\text{s}$ ($4/4$ legs, $2.935{\to}2.871$\,ms, $1{,}670{\to}1{,}756$\,tok/s).\par
\textsuperscript{d}Single-prompt ($1{\times}2$ seeds s0/s1) natural-EOS case study separating thinking ($1{,}916.0$/$1{,}937.4$) from answer ($2{,}826.5$/$3{,}334.4$\,tok/s).}
\end{table}

Three findings stand out across the three panels of Table~\ref{tab:sglang-bs1-dloop}. First, on the 484-problem public suite (Panel~A, early 1017, natural EOS), the engine preserves full lossless accuracy---\textbf{94.5\% / 98.0\%} on HumanEval (pass@1) and GSM8K---while spanning $1.1\text{k}$--$2.3\text{k}$\,tok/s across greedy and $T{=}1.0$ Spec-Bench domains. Second, on controlled $4\times$ ABBA Fixed8k progression relative to our initial W16-DLoop port M0 (not unmodified stock SGLang, Panel~B), M0$\to$M3 cuts step latency \textbf{10\%--14\%} down to $\sim 2.8$\,ms with zero host tail steps, lifting matched-acceptance throughput $+15\%$ to $\sim 3.1\text{k}$\,tok/s (while the stricter latency-tuned preset trades modest acceptance for minimum step time). Third, one unified lossless 1214 engine at production $T{=}1.0$ (Panel~C) sustains $\sim$\textbf{3.25k\,tok/s} on steady-state Fixed8k, $\sim 2.2\text{k}$\,tok/s on a two-seed long-CoT natural-EOS case study ($\sim 3.1\text{k}$\,tok/s on post-\texttt{</think>} answers), and \textbf{1.83k\,tok/s at 950K context}, where paired $4\times$ ABBA confirms exact \texttt{BlockAmax-Skip} saves $-64\,\mu\text{s}$/step across all four legs.

\paragraph{Why Coding and WebDev See Outsized Gains: Universal Step Latency vs.\ Workload-Dependent Acceptance.}
The spread between Fixed8k/answer bursts ($\sim 2.8\text{k}$--$3.3\text{k}$\,tok/s) and thinking or open Spec-Bench prompts ($\sim 1.1\text{k}$--$1.9\text{k}$\,tok/s) splits cleanly across Eq.~(\ref{eq:tps}). \emph{Denominator $\mathbb{E}[t_{\text{step}}]$ compression is workload-universal:} hardware PDL, Device Burst Graphs, 2-CTA/SM attention, and post-capture SASS accelerate every domain equally---on vanilla SGLang (Table~\ref{tab:sglang-tp8-pure-decode}), ShareGPT chat and HumanEval code run at virtually identical step latency at both $\text{BS}{=}1$ ($\sim 2.5$\,ms) and $\text{BS}{=}64$ ($\sim 14$\,ms), and controlled M0$\to$M3 optimization cuts step latency $10\%$--$14\%$ uniformly. Conversely, \emph{numerator $\mathbb{E}[C]$ drives workload-structured amplification} via three compounding mechanisms: \emph{pre-drafted reasoning-to-answer expansion (\texttt{thinking=On})}, where DeepSeek-V4.1 drafts page architecture and code inside \texttt{<think>...</think>} so post-\texttt{</think>} output becomes low-entropy blueprint expansion where GPU 3-gram suffix matching and DLoop nearly double acceptance ($\sim 4.7 \to \sim 9.0$), directly motivating our post-\texttt{</think>} / high-suffix slot-donation gate (Section~\ref{sec:tp8-eval}); \emph{inherent syntactic low entropy (\texttt{thinking=Off})}, where boilerplate (tags, CSS blocks, signatures, indentation) yields $\sim 50\%$ higher acceptance on HumanEval than ShareGPT at matched step latency (Table~\ref{tab:sglang-tp8-pure-decode}); and \emph{context-copy reuse}, where refactoring, RAG, and QA capture far more suffix/DLoop hits than high-entropy open translation or free-form chat.

\subsection{TP4+EP1 Multi-Batch Scaling and \texorpdfstring{$9.2\times$}{9.2x} Energy Cut under Constant \texorpdfstring{$P_{\text{TDP}}$}{PTDP}}
\label{sec:tp4-eval}

\begin{figure}[tbp]
  \centering
  \includeorplaceholder{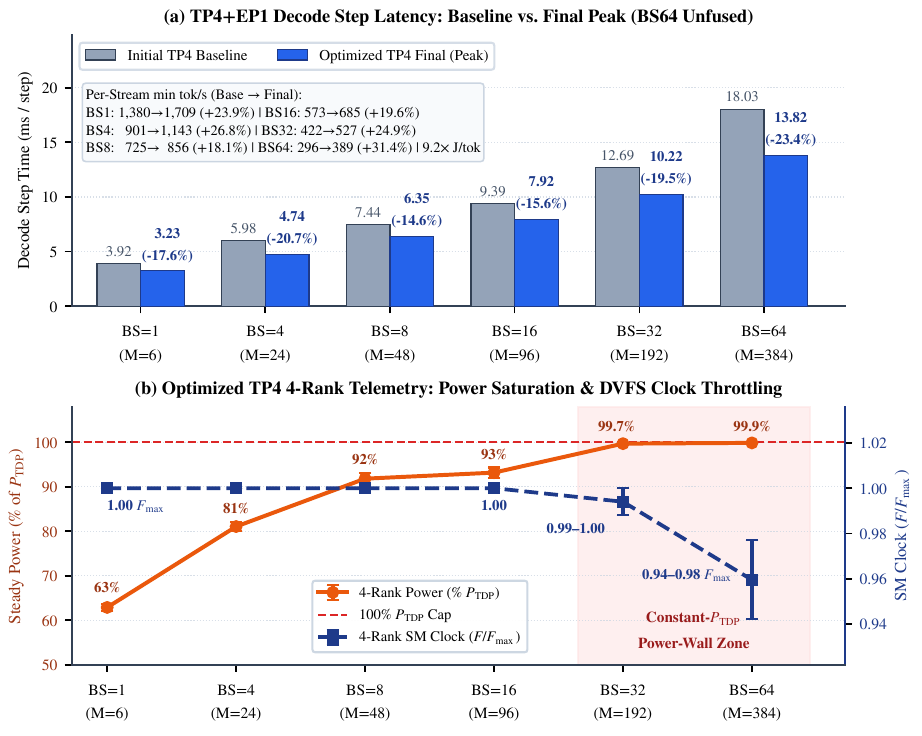}{0.96\linewidth}{Native SGLang TP4+EP1 Multi-Batch Scaling BS=1 to 64 with SM Power and Clock Telemetry}
  \caption{Vanilla SGLang TP4+EP1 scaling ($\text{BS}{=}1{\to}64$, 1017, shared prefix, $T{=}1.0$) and constant-$P_{\text{TDP}}$ throttling (Table~\ref{tab:sglang-tp4}). Regime-adaptive operators lift throughput up to $+31\%$ and cut steady-state energy $9.2\times$; once high concurrency pins GPUs above $99\%\,P_{\text{TDP}}$, SM clocks throttle below $F_{\max}$, validating Eq.~(\ref{eq:tdp-reversal}).}
  \label{fig:sglang-scaling}
\end{figure}

We next evaluate vanilla SGLang TP4+EP1 (early 1017, fixed $W{=}6$, shared Radix prefix, $T{=}1.0$, thinking=Off). Because shared-prefix 1017 $W{=}6$ achieves higher acceptance at a narrower width than unshared 1214 $W{=}8$ in Section~\ref{sec:tp8-eval}, absolute throughput is not directly comparable across tables. Table~\ref{tab:sglang-tp4} and Figure~\ref{fig:sglang-scaling} verify all three physical regimes:

\begin{table}[t]
\centering
\caption{Vanilla SGLang TP4+EP1 multi-batch scaling ($\text{BS}{=}1$--$64$, 1017, fixed verify width $W{=}6$, shared $23{,}388$-tok Radix prefix + $8{,}192$-tok decode, $T{=}1.0$, thinking=Off, \texttt{ignore\_eos}). \textbf{Workload boundary:} this shared-prefix 1017 $W{=}6$ TP4 cohort is strictly distinct from Table~\ref{tab:sglang-tp8-pure-decode} TP8 (1214, $W{=}8$, unshared Chat/Code prompts) and is non-comparable on absolute throughput. Batch-gated operators lift per-stream speed $+18.1\%$--$+31.4\%$ and cut steady-state energy per token $9.2\times$ ($1.00\times \to 0.11\times$; matched 1:1 with Figure~\ref{fig:sglang-scaling}).\textsuperscript{a,b,c}}
\label{tab:sglang-tp4}
\scriptsize
\renewcommand{\arraystretch}{1.18}
\setlength{\tabcolsep}{3.0pt}
\begin{tabularx}{\linewidth}{@{}rrrrccrY@{}}
\toprule
\textbf{BS ($M$)} & \textbf{Initial Base} & \textbf{Final Peak} & \textbf{Step Time} & \textbf{Gain vs.\ Base} & \textbf{SM Clock / Power} & \textbf{Rel.\textsuperscript{b}} & \textbf{Primary Physical} \\
 & \textbf{(tok/s)} & \textbf{(min tok/s\textsuperscript{a})} & \textbf{(ms)} & \textbf{(tok/s, step)} & \textbf{($F/F_{\max}$, $\%P_{\text{TDP}}$)} & \textbf{Energy} & \textbf{Regime} \\
\midrule
1 ($6$)   & 1,379.80 & 1,709.12\textsuperscript{a} & 3.2295  & $+23.9\%$ / $-17.6\%$ & $1.00$ / $62.1$--$63.6\%$      & $1.00\times$ & Launch / latency ($T{=}1.0$) \\
4 ($24$)  & 901.40   & 1,143.25 & 4.7438  & $+26.8\%$ / $-20.7\%$ & $1.00$ / $80.1$--$82.0\%$      & $0.48\times$ & Low-$M$ BW + latency \\
8 ($48$)  & 724.55   & 855.98   & 6.3534  & $+18.1\%$ / $-14.6\%$ & $1.00$ / $90.5$--$93.1\%$      & $0.36\times$ & Low--mid $M$ transition \\
16 ($96$) & 572.90   & 685.17   & 7.9224  & $+19.6\%$ / $-15.6\%$ & $1.00$ / $92.0$--$94.3\%$      & $0.23\times$ & Full SM + private-KV ramp \\
32 ($192$)& 421.79   & 526.80   & 10.2160 & $+24.9\%$ / $-19.5\%$ & $0.99$--$1.00$ / $99.5$--$99.9\%$ & $0.16\times$ & Near $P_{\text{TDP}}$ edge \\
64 ($384$)& 296.14   & \textbf{389.16}\textsuperscript{c} & 13.8203 & $\mathbf{+31.4\%}$ / $-23.4\%$ & $0.94$--$0.98$ / $99.8$--$99.9\%$ & $\mathbf{0.11\times}$ & Constant $P_{\text{TDP}}$ (unfused MoE) \\
\bottomrule
\end{tabularx}
\tablenote{%
\textsuperscript{a}\textbf{min tok/s} reports the slowest stream in the batch. At $T{=}1.0$, $\text{BS}{=}1$ combines $-17.6\%$ step reduction ($3.9196 \to 3.2295$\,ms, $+21.4\%$ constant acceptance) with $+2.07\%$ natural acceptance drift ($5.408 \to 5.520$).\par
\textsuperscript{b}\textbf{Rel.\ Energy} normalizes steady-state 4-rank energy per token to $\text{BS}{=}1 = 1.00\times$ ($9.2\times$ reduction at $\text{BS}{=}64$). A companion 512-tok non-TDP-saturated full-window out-of-band power cohort cuts integrated energy $11.2\times$.\par
\textsuperscript{c}Single consistent run using unfused MoE + separate MoE AllReduce (min $389.16$ / avg $396.45$\,tok/s, $25.4\text{k}$\,tok/s 4-rank aggregate at $13.8203$\,ms, $5.479$\,tok/step); experimental fused-MoE candidates regressed $+61\,\mu\text{s}$ at 8K steady-state and $+53$--$+132\,\mu\text{s}$ in controlled 512-tok palindromes.}
\end{table}

Three physical regimes emerge cleanly across Table~\ref{tab:sglang-tp4}. At full-clock, launch-bound $\text{BS}{=}1$--$8$, multi-batch Burst Graphs, zero-bubble split prep, and Early-PDL lift speed up to $+27\%$. At traffic-bound $\text{BS}{=}16$, where private KV dominates decode reads, combining single-CTA Zero-RoPE ($-50\%$ HBM), combine-norm, and \texttt{BlockAmax-Skip} ($-68\,\mu\text{s}$/step) yields $+20\%$. Finally, at TDP-pinned $\text{BS}{=}32$--$64$ ($>99\%\,P_{\text{TDP}}$, private KV overflowing L2, $>300/384$ active experts), energy-first \textbf{unfused} MoE paired with separate AllReduce, \texttt{BlockAmax-Skip}, and shared-Radix L2 preservation delivers \textbf{$+31\%$} throughput ($-23\%$ step time)---whereas experimental fused MoE+AllReduce regressed in controlled palindromes ($\eta_P > 1$)---slashing steady-state energy per token \textbf{$9.2\times$} (normalized trajectory and companion full-window telemetry in Table~\ref{tab:sglang-tp4}).

\subsection{TP8+EP1 Pure-Decode Scaling, Slot Donation, and PD Disaggregation Proof}
\label{sec:tp8-eval}

\begin{figure}[tbp]
  \centering
  \includeorplaceholder{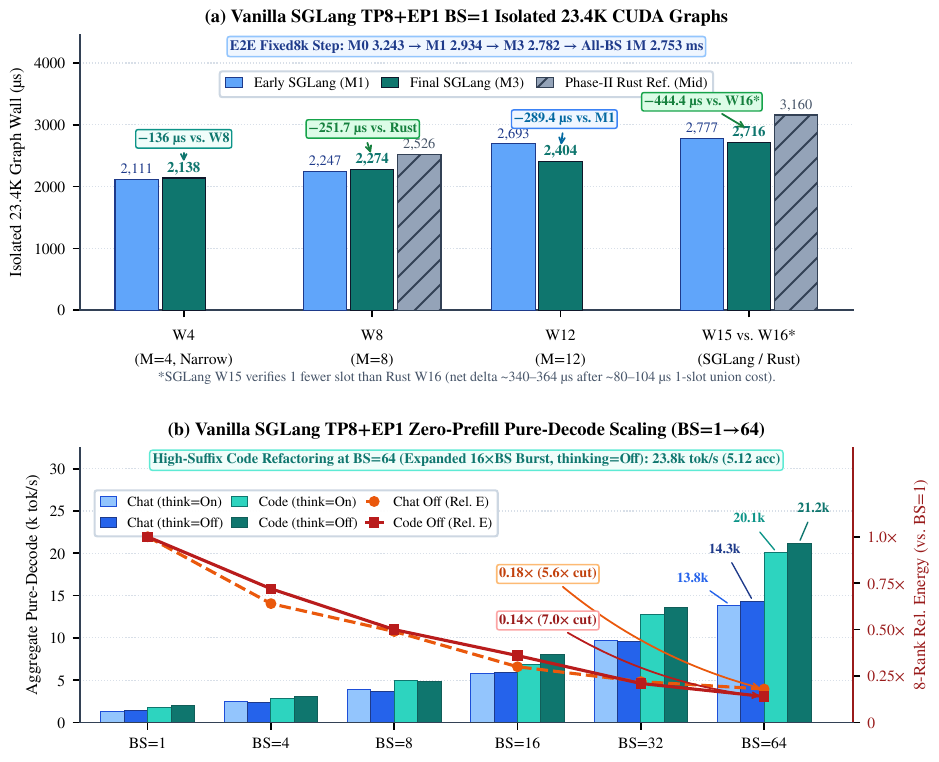}{0.96\linewidth}{Vanilla SGLang TP8+EP1 BS=1 Isolated 23.4K Graphs and BS=1 to 64 Pure-Decode Scaling}
  \caption{Vanilla SGLang TP8+EP1 scaling from isolated single-stream graphs to $\text{BS}{=}64$ pure decode (Table~\ref{tab:sglang-tp8-pure-decode}). (a)~Isolated graphs: final SGLang M3 cuts W12 by $\sim 289\,\mu\text{s}$ vs.\ M1 and surpasses our standalone Rust prototype by $10\%$ at matched W8. (b)~Zero-prefill full-concurrency pure decode scales monotonically to $14.3\text{k}$--$21.2\text{k}$\,tok/s (thinking=Off) while cutting eight-rank energy $5.6\times$--$7.0\times$ relative to $\text{BS}{=}1$.}
  \label{fig:sglang-bs1-scaling}
\end{figure}

We next swept $\text{BS}{=}1$--$64$ on resident vanilla SGLang TP8+EP1 (1214, $T{=}1.0$, unshared ShareGPT-V3 chat and HumanEval code, fixed 2K output) via a zero-GIL SSE harness measuring strictly inside the simultaneous full-concurrency window $[\max_i t_{\text{first},i}, \min_i t_{\text{last},i}]$, cross-checked within $<3\%$ median delta against independent server telemetry (Table~\ref{tab:sglang-tp8-pure-decode} and Figure~\ref{fig:sglang-bs1-scaling}).

\begin{table}[t]
\centering
\caption{Zero-prefill, zero-drain pure-decode scaling ($\text{BS}{=}1$--$64$, $T{=}1.0$, fixed $2{,}048$-tok output, unshared Chat/Code prompts, 1214) on vanilla SGLang TP8+EP1 inside the simultaneous full-concurrency window $[\max_i t_{\text{first},i}, \min_i t_{\text{last},i}]$ (16-proc zero-GIL SSE; median delta $2.7\%$ vs.\ server telemetry, $2.3\%$ for $\text{BS}{>}1$). Aggregate throughput reaches $14.3\text{k}$--$21.2\text{k}$\,tok/s (Off) and $13.8\text{k}$--$20.1\text{k}$ (On) while cutting eight-rank energy per token $5.6\times$--$7.7\times$ relative to $\text{BS}{=}1$.\textsuperscript{a,b}}
\label{tab:sglang-tp8-pure-decode}
\scriptsize
\renewcommand{\arraystretch}{1.13}
\setlength{\tabcolsep}{2.2pt}
\begin{tabular*}{\linewidth}{@{\extracolsep{\fill}}rrrrrrrrrrrr@{}}
\toprule
 & \multicolumn{5}{c}{\textbf{ShareGPT-V3 Open Chat}} & \multicolumn{5}{c}{\textbf{HumanEval Code Generation}} & \textbf{Code /} \\
\cmidrule(lr){2-6}\cmidrule(lr){7-11}
\textbf{BS} & \textbf{Agg (SSE)} & \textbf{Per-Req} & \textbf{Iter (Srv)} & \textbf{Accept} & \textbf{Rel.\ E} & \textbf{Agg (SSE)} & \textbf{Per-Req} & \textbf{Iter (Srv)} & \textbf{Accept} & \textbf{Rel.\ E} & \textbf{Chat} \\
 & \textbf{(tok/s)} & \textbf{(SSE)} & \textbf{(ms)} & \textbf{(Srv)} & \textbf{(vs.\ BS1)} & \textbf{(tok/s)} & \textbf{(SSE)} & \textbf{(ms)} & \textbf{(Srv)} & \textbf{(vs.\ BS1)} & \textbf{Ratio} \\
\midrule
\multicolumn{12}{@{}l}{\textbf{Panel A: thinking=Off (Zero-Prefill, Zero-Drain Full-BS Window, Fixed 2,048 Tokens, $T{=}1.0$)\textsuperscript{a}}} \\
\midrule
1  & 1,389.7  & 1,389.7 & 2.44  & 3.62 & $1.00\times$ & 2,051.0  & 2,051.0 & 2.50  & 5.47 & $1.00\times$ & $1.48\times$ \\
4  & 2,411.1  & 602.8   & 5.66  & 3.70 & $0.64\times$ & 3,084.6  & 771.2   & 5.70  & 4.57 & $0.72\times$ & $1.28\times$ \\
8  & 3,700.4  & 462.5   & 7.12  & 3.46 & $0.49\times$ & 4,860.9  & 607.6   & 7.23  & 4.45 & $0.50\times$ & $1.31\times$ \\
16 & 5,950.9  & 371.9   & 9.70  & 3.71 & $0.30\times$ & 8,068.7  & 504.3   & 9.43  & 4.83 & $0.36\times$ & $1.36\times$ \\
32 & 9,602.0  & 300.1   & 11.36 & 3.46 & $0.22\times$ & 13,598.0 & 424.9   & 11.12 & 4.72 & $0.21\times$ & $1.42\times$ \\
\textbf{64 (Off)} & \textbf{14,324.6} & 223.8 & 14.50 & 3.50 & $0.18\times$ & \textbf{21,166.9} & 330.7 & 13.70 & 4.60 & $0.14\times$ & $1.48\times$ \\
\midrule
\multicolumn{12}{@{}l}{\textbf{Panel B: thinking=On (Production Default Reasoning, Fixed 2,048 Tokens, $T{=}1.0$)\textsuperscript{b}}} \\
\midrule
1  & 1,318.9  & 1,318.9 & 2.39  & 3.36 & $1.00\times$ & 1,719.4  & 1,719.4 & 2.43  & 4.45 & $1.00\times$ & $1.30\times$ \\
4  & 2,530.5  & 632.6   & 5.58  & 3.59 & $0.72\times$ & 2,816.4  & 704.1   & 5.62  & 4.05 & $0.83\times$ & $1.11\times$ \\
8  & 3,958.8  & 494.8   & 7.26  & 3.95 & $0.53\times$ & 4,961.3  & 620.2   & 6.88  & 4.33 & $0.53\times$ & $1.25\times$ \\
16 & 5,836.1  & 364.8   & 9.20  & 3.48 & $0.33\times$ & 6,914.8  & 432.2   & 9.19  & 4.05 & $0.30\times$ & $1.18\times$ \\
32 & 9,710.8  & 303.5   & 11.26 & 3.49 & $0.20\times$ & 12,816.9 & 400.5   & 10.50 & 4.31 & $0.22\times$ & $1.32\times$ \\
\textbf{64 (On)} & \textbf{13,840.7} & 216.3 & 14.15 & 3.31 & $0.15\times$ & \textbf{20,072.4} & 313.6 & 13.56 & 4.37 & $0.13\times$ & $1.45\times$ \\
\bottomrule
\end{tabular*}
\tablenote{%
\textsuperscript{a}\textbf{Clock reconciliation:} the $2\%$--$9\%$ spread between SSE full-overlap windows and full-request server means reflects lower early-prefix acceptance inside the overlap window ($\text{BS}{=}8$ On chat: $-9.06\%$, window $3.594$ vs.\ full $3.951$). $\text{BS}{=}1$ runs W16-DLoop; $\text{BS}{=}4$--$64$ run static W8 (slot donation off). Single-wave E2E (incl.\ prefill/drain) at $\text{BS}{=}64$: $11.3\text{k}$--$12.0\text{k}$ (chat), $16.0\text{k}$--$17.1\text{k}$ (code).\par
\textsuperscript{b}\textbf{Rel.\ E} normalizes 8-rank energy per token to $\text{BS}{=}1 = 1.00\times$ within each panel and domain ($5.6\times$/$7.0\times$ cut Off; $6.6\times$/$7.7\times$ cut On). Companion $\text{BS}{=}64$ cells: \texttt{reasoning\_effort=low} code $20{,}742.0$\,tok/s ($13.76$\,ms, $4.49$\,acc); high-suffix $16{\times}\text{BS}$ burst (Off) $23{,}811.9$\,tok/s ($5.12$\,acc; server $23{,}244.7$); 1017 replicates $\text{BS}{=}64$ at $21{,}201.0$ (Off) / $20{,}349.7$ (On).}
\end{table}

Four operational results stand out:
\begin{enumerate}
  \item \textbf{Monotonic Pure-Decode Scaling and TP8 Thermal Headroom:} Aggregate pure decode climbs monotonically to \textbf{$14.3\text{k}$--$21.2\text{k}$\,tok/s} (thinking=Off) and \textbf{$13.8\text{k}$--$20.1\text{k}$\,tok/s} (thinking=On, with high-suffix burst refactoring reaching $23.8\text{k}$), cutting eight-rank energy per token $5.6\times$--$7.7\times$ relative to $\text{BS}{=}1$ (full cell and E2E values in Table~\ref{tab:sglang-tp8-pure-decode}). Unlike TP4, TP8 stays unthrottled ($81\%$--$95\%\,P_{\text{TDP}}$) because doubling ranks halves per-GPU MoE intensity.
  \item \textbf{Gated Slot Donation vs.\ Budget Doubling:} Redistributing slots ($\mathrm{W4}{\to}\mathrm{W16}$) toward high-suffix streams inside a budget-conserving $8{\times}\text{BS}$ graph lifts $\text{BS}{=}4$--$16$ pure decode $+2\%$--$13\%$ across single-domain and mixed ABBA runs. High-suffix / post-\texttt{</think>} gating is mandatory to hold homogeneous-batch drift below $1\%$ (un-gated donation regressed homogeneous batches up to $-8\%$), whereas unconditional $16{\times}\text{BS}$ budget doubling loses up to $-23\%$ due to the MoE union tax.
  \item \textbf{Colocated High-Churn Knee at $\text{BS}{=}32$:} Under continuous saturated-arrival ($3\times\text{BS}$) short-output churn (512-tok, 1214, thinking=Off), throughput peaks or hits its efficiency knee at $\text{BS}{=}32$ ($\sim 9\text{k}$--$11\text{k}$\,tok/s) before step latency doubles at $\text{BS}{=}64$.
  \item \textbf{Why 100\% Prefix Caching Cannot Substitute for PD Disaggregation:} Prewarming every prompt into RadixCache ($100\%$ prefix hit) still leaves $\text{BS}{=}64$ step latency doubled ($\sim 25$--$32$\,ms, with chat peaking at $9.2\text{k}$ at $\text{BS}{=}32$ and dropping to $8.2\text{k}$ at $\text{BS}{=}64$). At $\text{BS}{=}64$ with short outputs, a request finishes every couple of steps, interrupting CUDA-Graph decoding with a non-graphed single-token speculative extend step even at $100\%$ KV hit. Sustaining the $13.8\text{k}$--$21.2\text{k}$\,tok/s pure-decode ceiling under high churn therefore requires \textbf{PD disaggregation}~\cite{zhong2024distserve,qin2025mooncake} or CUDA-graphed single-token speculative extension.
\end{enumerate}

% ============================================================================
\section{Fenjue \& Sharinga: How an Automated Dual-Loop Factory Built This Engine}
\label{sec:factory}
% ============================================================================

Having established the silicon laws and unified SGLang engine, we now recount the 120-day engineering journey that produced them. Across all three architectural pivots, human engineers focused on physical modeling, architecture selection, and verification-contract design, while coding agents read traces and disassemblies of our own self-compiled kernels and synthesized \textbf{all CUDA, SASS, and engine optimization code} (zero lines hand-written by a human).

\subsection{Sharinga Four-Layer Observability, Baseline Analysis, and Ruler Calibration}
\label{sec:sharinga}

\begin{figure}[tbp]
  \centering
  \includeorplaceholder{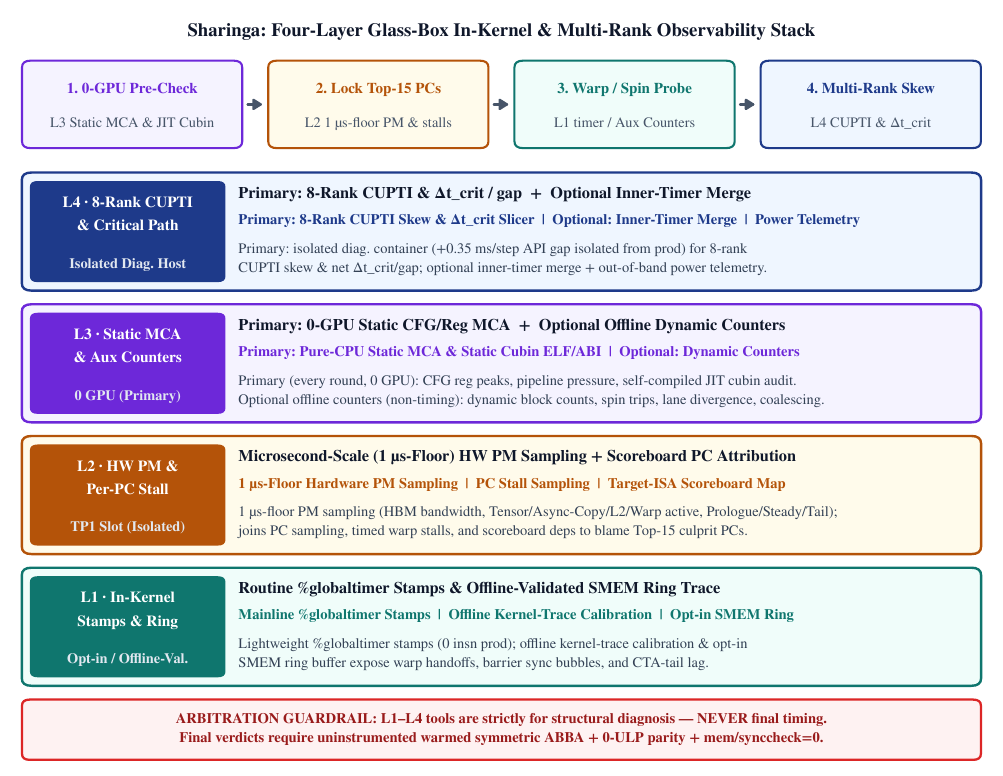}{0.96\linewidth}{Sharinga Four-Layer Glass-Box Observability Stack}
  \caption{The \emph{Sharinga} four-layer offline observability stack: zero-GPU static MCA and self-compiled JIT cubin auditing with optional offline counters (L3), microsecond hardware PM and per-PC stall attribution (L2), compile-gated \texttt{\%globaltimer} stamps with opt-in SMEM ring traces (L1), and isolated-container eight-rank CUPTI $\Delta t_{\text{crit}}$ accounting with out-of-band power telemetry (L4). Speed verdicts always come from uninstrumented interleaved ABBA runs.}
  \label{fig:xray-stack}
\end{figure}

Host timelines such as CUPTI report kernel boundaries cleanly yet leave the interior of $10$--$40\,\mu\text{s}$ warp-specialized kernels opaque. To expose intra-kernel bubbles and multi-rank skew without contaminating production timings, \emph{Sharinga} organizes strictly offline diagnostics into four layers (Figure~\ref{fig:xray-stack}):
\begin{enumerate}
  \item \textbf{Layer 1 --- In-Kernel Clock Stamping \& Opt-In Ring Trace:} Compile-time-gated \texttt{\%globaltimer} stamps (zero instructions in production) and offline kernel-trace calibration~\cite{huang2026gwatch} isolate stage latencies and tail-SM stragglers, complemented offline by an opt-in lock-free SMEM ring tracer with Perfetto export.
  \item \textbf{Layer 2 --- Hardware PM Sampling \& Per-PC Attribution:} Microsecond-resolution Nsight Compute~\cite{nvidia2024nsight} PM curves paired with PC stall sampling and scoreboard metadata (\texttt{nvdisasm-re}~\cite{edmcman2026nvdisasmre}) separate HBM saturation from launch spread, spin polling, and scoreboard stalls.
  \item \textbf{Layer 3 --- Primary Zero-GPU Static Machine-Code Analysis (MCA), JIT Cubin Audit, \& Optional Counters:} Every candidate first undergoes zero-GPU static machine-code analysis (MCA) for register live-range peaks and pipeline pressure, paired with static ELF/ABI/\texttt{cubit} legality auditing strictly on our own self-compiled JIT kernels. Optional dynamic NVBit~\cite{villa2019nvbit} instrumentation measures block counts, spin trips, warp divergence, and coalescing strictly offline.
  \item \textbf{Layer 4 --- Isolated Eight-Rank CUPTI, Net Critical-Path Accounting, \& Uninstrumented Telemetry:} Because enabling the serving profiler API leaves a residual \textbf{$+0.35$\,ms/step} host dispatch gap even after profiling stops, diagnostic containers stay physically isolated from production timing containers. Slicing Burst-Graph CUPTI traces by step and computing exact \emph{net critical-path advancement} ($\Delta t_{\text{crit}} = \max(0,\, t_{\text{end}} - \max_{j<i} t_{\text{end},j})$) plus inter-kernel dead gaps immediately caught a $124\,\mu\text{s}$ unroll dispatch stall, a silent duplicate draft projection across widths, and unmasked serial gating. Uninstrumented out-of-band power telemetry monitors sustained TDP regimes in production.
\end{enumerate}

\paragraph{Forged in Phase~I: Persistent-Kernel Baseline Analysis and Ruler Calibration.}
This stack was forged during Phase~I while evaluating a persistent-kernel baseline inspired by TileRT~\cite{tileai2025tilert} on 78-layer GLM-5.1. Combining launch-timeline tracing, dose-response calibrated kernel probes~\cite{huang2026gwatch} (cutting probe overhead from $\sim 50\%$ down to $\sim 1.3\%$), CUTLASS CuTe DSL in-kernel tracing (IKET~\cite{nvidia2024nsight}, bounded as non-timing due to L2-reset protocol deviation), and a discrete-event DAG schedule simulator ($<0.8\,\mu\text{s}$ leave-one-out error) achieved full-tensor 0-ULP behavioral parity while exposing the monolithic megakernel occupancy ceiling that triggered Phase~II.

Equally decisive was \emph{calibrating the ruler}. During Phase~I, replacing $20$\,ms/layer Python dispatch with an eight-thread C++ coordinator ($0.3$\,ms/layer) initially passed verification with zero numerical difference and an identical argmax token. Auditing the harness uncovered a buffer-aliasing bug: the hook read rank~1 instead of rank~0, leaving rank~0 unchecked. Enforcing known-answer probes, non-zero payload checks, and per-rank assertions caught the defect immediately. Similarly, our \emph{same-arena CUDAGraph caliper}---running candidate and reference kernels back-to-back inside one captured graph under cold-L2 and hot-L2 protocols---caught an eager-benchmark illusion in our MoE router where eager scratch resets inflated a $\sim 7\,\mu\text{s}$ graphed kernel to $\sim 43\,\mu\text{s}$ (Section~\ref{sec:falsifications}).

\subsection{Dual-Loop Verifiable Evolution and Meta-Level RSI}
\label{sec:dual-loop}

Treating the unified vanilla SGLang engine (with frozen base weights) strictly as the \textbf{frozen target serving engine}, \emph{Fenjue \& Sharinga} organizes all persistent code and algorithmic progress into \textbf{two nested evolution loops} separated by whether an intervention approaches the current ceiling or shifts the ceiling itself (Figure~\ref{fig:hero}(a)):
\begin{itemize}
  \item \textbf{Inner Evolution (min--hr $\cdot$ Fixed-Ceiling Exploitation):} Holding architecture and verification contract fixed, \emph{Sharinga} replays uninstrumented production snapshots offline to isolate critical-path stalls. Coding agents synthesize CUDA kernels, graph schedules, memory layouts, audited post-capture SASS passes, and L-BFGS cost recalibrations; only net-positive winners clearing \emph{Fenjue}'s 0-ULP and warmed ABBA gates promote downward across the zero-drift barrier. Search evolved across two generations: \emph{Gen-1 (Reference-Guided Dual-Track Beam Search)} preserved a bitwise-correct Architecture Head alongside a cohort-locked Performance Head, a Tabu Falsification Ledger, and a five-retry circuit breaker during Phase~I parity; \emph{Gen-2 (Physical-Floor Funnel)} replaced the external reference oracle with Tier~0A--2 headroom pruning ($<0.1\%$ ceiling cut), a three-stage parallel funnel (zero-GPU static MCA/SASS gate $\to$ concurrent three-GPU $<30$\,s Fast-Screen $\to$ eight-rank $4\times$ ABBA with wave crossover), and iterative weak decoupling of $\mathbb{E}[C]$ and $\mathbb{E}[t_{\text{step}}]$ in Eq.~(\ref{eq:tps}).
  \item \textbf{Outer Evolution (day--wk $\cdot$ Ceiling-Shifting Exploration \& Assimilation):} Whenever inner exploitation nears the Tier~2 floor, engineers explore paradigm shifts across external public systems (TileRT, Baseten's \texttt{deepseek-ultrafast} hardware-PDL paradigm, Together/RSInfer continual compilation, speculative prototypes Weave/DFly2/DICE), speculative contracts (DLoop, 33 tree kernels, wider verification), and model-architecture probes (Looped-DeepSeek-V4.1-Flash~\cite{loopeddeepseek2026}, six-family sweep). Every outer candidate faces the identical \emph{Sharinga} physical audit and \emph{Fenjue} silicon bar; rejects harden the tabu ledger, while survivors lift the baseline handed back to inner evolution.
\end{itemize}

\paragraph{Meta-Level Recursive Self-Improvement (RSI) Boundaries and Candidate Funnel.}
Recursion operates at the \emph{engineering-apparatus level} rather than via weight self-modification (base weights stay frozen). Once human engineers defined the physical models, verification contracts, and initial crucible, coding agents recursively upgraded their own substrate---compressing VMM turnaround from $\sim 200$\,s restarts to $\sim 16$\,ms flag-only resets, distilling raw NCU dumps into structured skill cards, and codifying silicon failures into automated tabu ledgers and default-off/ABI meta-gates---so late-stage inner evolution ran predominantly automatically. Across 120 days, the candidate funnel narrowed sharply at each gate: \textbf{$1{,}500$--$1{,}800$} unique GPU-executed agent candidates $\to$ \textbf{$\sim 600$--$650$} clearing $<30$\,s 0-ULP/sanitizer screens for cold-L2 or ABBA verdicts $\to$ hundreds of additive JIT CUDA extensions and statically audited post-capture schedules on our own JIT kernels promoted into production.

\subsection{Resident VMM Crucible, Closed-Loop RSI Trace, and Six-Family Transferability}
\label{sec:crucible}

Running closed-loop search on an eight-rank engine exposed \emph{default-off baseline contamination}: adding a single disabled conditional branch inside a shared hot kernel perturbed register allocation and slowed the unmodified baseline by \textbf{$-2.9\%$}. Inspired by continual-compilation serving in Together Compiler~\cite{together2026compiler} and RSInfer~\cite{rsinfer2026}, \emph{Fenjue} enforces two primitives: a \textbf{Default-Off Per-Function SASS Identity Gate} checking bitwise machine-code identity of all pre-existing kernels whenever new hooks are off, and a \textbf{Persistent CUDA VMM Weight Pool} pinning weights across restarts (leaving ample device HBM free for concurrent Fast-Screens). Full restarts drop from $\sim 200$\,s to under a minute, live cubin hot-swaps execute in sub-second time, full 24-graph recaptures run in $10$--$16$\,s, and flag-only metadata resets execute in \textbf{$\sim 16$\,ms} with no graph capture and zero memory leak.

\paragraph{Closed-Loop RSI Trace and Operational Lessons.}
In one automated inner-evolution cycle, \emph{Sharinga} traces exposed four warps sitting idle during peer-fabric synchronization inside our lock-free draft-sampling collective. Pre-reducing per-tile softmax denominators in registers into a compact summary at zero marginal cost let downstream gating skip rescanning full draft logits---collapsing over a hundred CTAs by $>15\times$ bit-exactly---clearing the 0-ULP screen and ABBA to lock in $-28\,\mu\text{s}$/step at $\text{BS}{=}1$. Operating this crucible surfaced three qualitative lessons: default coding agents are \emph{over-defensive}, triggering full eight-GPU restarts for two-line edits until Fast-Screen separation broke the habit; sub-minute turnaround flipped the bottleneck from \textbf{GPU-bound to token-bound}; and execution-verified benchmarks such as KernelBench~\cite{kernelbench2025} select stronger kernel agents than chat leaderboards, favoring frontier models for diagnosis paired with cheaper workers fed structured skill cards and X-Ray reports.

\paragraph{Six-Family Architecture Transferability.}
Across six heterogeneous model families on exploratory TP8 single-stream probes (Table~\ref{tab:cross-arch}; prompt and speculative regimes vary by architecture and are not directly cross-comparable with Section~\ref{sec:eval}'s SLA suites), short-to-medium-context $\text{BS}{=}1$ performance bring-up compressed from $\sim 3$ months on initial 78-layer GLM-5.1 parity to \textbf{$1.5$--$3$ days} per new architecture---spanning FP4 GLM-5.3, trillion-scale MiMo-V2.5-Pro (clearing $1\text{k}$\,tok/s in $1.5$ days) and its 1-day MiMo-V2.6-Pro port, our early DeepSeek-V4.1-Flash prototype, and non-autoregressive DiffusionGemma (reaching $\sim 8\text{k}$\,tok/s after tuning). Extending a new model beyond short-to-medium-context $\text{BS}{=}1$ to full context-length coverage and broader multi-BS tier matrices adds engineering scope---typically \textbf{$3$--$7$ days}, scaling positively with the number of target $(\text{context}, \text{BS})$ regime combinations and distinct kernels to optimize---which future refinements to our RSI workflow and orchestration flow can further compress. Notably, dense Qwen3.8-27B stalled at $735$\,tok/s---slower than trillion-parameter sparse MoE---confirming that \textbf{model architecture sets the physical ceiling; systems optimization only approaches it.}

\begin{table}[t]
\centering
\caption{Exploratory non-SLA cross-architecture single-stream sweep validating methodology portability across six heterogeneous model families on TP8 (short-to-medium-context $\text{BS}{=}1$ pure decode excluding prefill, Section~\ref{sec:crucible}). After initial 78-layer GLM-5.1 parity solidified whole-graph verification ($\sim 3$ months, building on TileRT's $\sim 400$\,tok/s reference~\cite{tileai2025tilert}), short-to-medium-context $\text{BS}{=}1$ bring-up compressed to $1.5$--$3$ days per new family (expanding to full context-length coverage and multi-BS tier matrices typically requires $3$--$7$ days, scaling with regime combinations and target operators). Each row reflects that architecture's native sampling, speculation, and prompt regime; absolute tok/s values are strictly non-SLA and must not be cross-compared across models or with Section~\ref{sec:eval}'s vanilla SGLang suites.}
\label{tab:cross-arch}
\footnotesize
\renewcommand{\arraystretch}{1.15}
\setlength{\tabcolsep}{3.6pt}
\begin{tabularx}{\linewidth}{@{}L{2.35cm}L{2.35cm}L{1.45cm}L{2.50cm}R{1.65cm}Y@{}}
\toprule
\textbf{Model Family} & \textbf{Arch.\ / Precision} & \textbf{Bring-Up} & \textbf{Sampling \& Spec.\ Regime} & \textbf{Pure Decode (tok/s)} & \textbf{Architectural / Portability Observation} \\
\midrule
GLM-5.1 & 78L Sparse MoE (FP8) & $\sim 3$\,mo \textit{(init)} & Spec.\ seq4+MTP ($T{=}1.0$--$0.0$) & $504$--$515$ & Full-tensor 0-diff parity ($504$ think / $510$ chat / $515$ greedy) \\
\addlinespace[2pt]
GLM-5.3 & FP4/FP8 Sparse MoE & $2$--$3$\,d & Spec.\ (2 draft pkgs$^\star$) & $605$--$625$ & Quantized upgrade; seq8+DF2 $605$ ans ($364$ full), seq4+MTP $624.7$ greedy \\
\addlinespace[2pt]
MiMo-V2.5-Pro & 1.02T/42B MoE (MXFP4/FP8) & $1.5$\,d & Spec.\ seq8+DFlash ($1{+}7$, greedy) & $872$--$1{,}073$ & Clears $1\text{k}$\,tok/s in $1.5$\,d ($6.3$\,ms/rd; $1{,}049$--$1{,}073$ ans, $900$ no-thk, $872$--$942$ short thk) \\
\addlinespace[2pt]
MiMo-V2.6-Pro & 1.02T/42B MoE (MXFP4/FP8) & $+1$\,d$^\dagger$ & Spec.\ seq8+DFlash ($1{+}7$) & $922$--$1{,}095$ & 1-day generational port: full chat $T{=}1.0$ ($922$), no-thk $1{,}000$, greedy ans $1{,}095$ \\
\addlinespace[2pt]
DeepSeek-V4.1-Flash & 40L Sparse MoE (FP8/FP4) & $<2$\,d & Spec.\ DSpark (width 7; $T{=}1.0$--$0.0$) & $1{,}071$--$1{,}201$ & Pre-PDL prototype ($1{,}071$ $T{=}1.0$ / $1{,}201$ greedy); $>2.5\times$ post PDL+DLoop \\
\addlinespace[2pt]
DiffusionGemma & 26B Non-AR Diffusion (FP4) & $2$\,d $+ 5$\,d opt & Non-AR (no spec.); 256-tok canvas & $7{,}941$--$8{,}091$ & Parallel denoising (client $7{,}941$ / srv $8{,}091$); breaks serial AR ceiling$^\ddagger$ \\
\addlinespace[2pt]
Qwen3.8-27B \textit{(counterex.)} & 27B Hybrid Dense (GDN/GQA) & Early stop & Spec.\ DFlash2 ($T{=}0.0$, Off) & $735$ & Slower than 1T MoE (code $120{\to}4096$): architecture sets the ceiling \\
\bottomrule
\end{tabularx}
\tablenote{$^\dagger$1-day generational port and validation of MiMo-V2.6-Pro (MOPD) directly atop the 1.5-day MiMo-V2.5-Pro stack (70L, 200K cache). \quad $^\star$GLM-5.3 spans two draft packages (seq8+DFlash2 $T{=}1.0$ answer-segment $605$ vs.\ $364$ full-response; seq4+MTP $T{=}0.0$ greedy $624.7$). \quad $^\ddagger$Non-autoregressive 256-token parallel canvas denoising; not comparable to token-by-token autoregressive decoding. DeepSeek-V4.1-Flash reflects initial $<2$\,d bring-up prior to Section~\ref{sec:eval}'s production vanilla SGLang PDL + DLoop stack.}
\end{table}

% ============================================================================
\section{Silicon-Falsified Dead Ends and Hardware Co-Design}
\label{sec:falsifications}
% ============================================================================

\subsection{Six Silicon-Falsified Dead Ends}
\label{sec:unsuccessful}

Following negative-result analyses in frontier technical reports~\cite{deepseek2025r1}, Table~\ref{tab:falsifications} archives six high-effort directions permanently retired on real multi-GPU silicon:

\begin{table}[t]
\centering
\caption{Six silicon-falsified directions permanently retired from production across microarchitecture, sparse MoE speculation, external recipes, and recurrent-depth inference (aligned 1:1 with Section~\ref{sec:unsuccessful}).}
\label{tab:falsifications}
\footnotesize
\renewcommand{\arraystretch}{1.12}
\setlength{\tabcolsep}{4.6pt}
\begin{tabularx}{\linewidth}{@{}L{3.05cm}L{2.75cm}L{5.0cm}Y@{}}
\toprule
\textbf{Candidate / Line} & \textbf{Initial Hypothesis} & \textbf{Measured Silicon Outcome} & \textbf{Root Cause \& Lesson} \\
\midrule
1. 40L Persistent Mega-Kernel [Single-GPU micro] & Eliminate 450+ serial hops across 40 layers & Output fusion $+1.10$--$+2.42\,\mu\text{s}$/L; atomic barrier $+3.33\,\mu\text{s}$/L; full-device MoE queue ($27/45$ experts): $+2.47$--$+3.62\,\mu\text{s}$/L ($+99$--$145\,\mu\text{s}$/step) & Hardware PDL ($0.726\,\mu\text{s}$/hop) + 2-CTA/SM specialists beat software barriers and 1-CTA/SM queues. \\
\addlinespace[2.5pt]
2. Wide 24/32-Slot Verify, Shallow Bridges \& Top-$k$ Pruning [Rust TP8] & Amortize weights over 24--32 slots; cheap R2 bridge; prune top-$k$ & 24-slot $-15.5\%$, 32-slot $-26.2\%$ answer (adaptive $-0.68\%$); bridge $\Delta\mathbb{E}[C]{=}{+}1.12 \ll {+}2.39$; top-$k$ $384/256$: $-1.83\%/-3.99\%$ & Active-expert union ($79.0\,\mu\text{s}$/slot, $3.9$--$4.2$\,ms W24 wall) hits bandwidth before compute; shallow bridges lose 40L context. \\
\addlinespace[2.5pt]
3. 33 Bit-Exact 5+1+1 Tree Kernels [Rust TP8] & Pack 5+1+1 tree in 8 slots ($\sim 5\%$ OOD) & No mode wins across tasks: Compiler $-1.4$ to $-3.4\%$, CN Raft $-0.7$ to $-7.1\%$, long-CoT Baseline Tree $-118$\,tok/s answer & Offline proxy omitted forfeited linear Block Verification and 40L padding ($\sim{+}70$--$120\,\mu\text{s}$/step); all 33 retired. \\
\addlinespace[2.5pt]
4. $\sim 14\text{B}$ Draft Tuning \& 7 SGLang Traps [TP8/TP4] & Unfreeze draft experts; unroll \texttt{WHILE}; rewrite router; bypass L2 & Expert tuning $\sim{-}58$\,tok/s; \texttt{WHILE} unroll $+90\,\mu\text{s}$ ($124\,\mu\text{s}$ stall); router $+71\,\mu\text{s}$; $\text{BS}{=}64$ pre-attn $+185\,\mu\text{s}$; L2 bypass $+276$--$+398\,\mu\text{s}$ & Small-corpus tuning shifts routing; eager router timing hid reset cost ($\sim 7$ vs.\ $43\,\mu\text{s}$); $\text{BS}{=}64$ hits TDP and evicts shared Radix prefix. \\
\addlinespace[2.5pt]
5. Dense \& Large-EP Speculative Recipes [TP8 BS=1] & Port external EP/sparse-KV/pre-sample recipes verbatim & Weave EP scheduler adds $>120\,\mu\text{s}$ with zero dup tokens; DFly2 caps width at 6 slots; DICE yields negligible lift under Block Verification & External recipes must be audited against the target parallelism and verification contract before porting. \\
\addlinespace[2.5pt]
6. Recurrent-Depth Probe (Looped-DeepSeek~\cite{loopeddeepseek2026}) [TP4+EP4] & Shorten CoT enough to beat 52L/64L cost & Matches stock accuracy on 128K subset, yet $R_{\text{loop}}{=}2$ $+121\%$ wall, $R_{\text{loop}}{=}3$ $+45\%$ ($-15\%$ think vs.\ $\sim 37\%$ breakeven) & Explicit test-time compute tradeoff, not free speedup; stock draft heads retain $3.25$--$3.46$ accept length at $R_{\text{loop}}{=}2/3$. \\
\bottomrule
\end{tabularx}
\end{table}

\begin{enumerate}
  \item \textbf{40-Layer Persistent Megakernels vs.\ Hardware PDL:} Every monolithic fusion cut regressed against sub-microsecond hardware PDL plus 2-CTA/SM specialists across spatial output fusion, software atomic barriers, and a full-device dynamic MoE work queue (per-layer penalties in Table~\ref{tab:falsifications}). \emph{Lesson: hardware launch chaining with right-sized specialists dominates monolithic fusion whenever register and SMEM budgets vary sharply across operators.}
  \item \textbf{Wide 24/32-Slot Verification, Shallow Bridges, and Target Top-$k$ Pruning:} Active-expert union growth pushed wide verification into $\sim 4{+}$\,ms bandwidth walls, regressing answer throughput $-16\%$ (24-slot) and $-26\%$ (32-slot) while training-free round-2 bridges fell far short of breakeven and sparse top-$k$ pruning lost accuracy-adjusted speed (Table~\ref{tab:falsifications}). \emph{Lesson: sparse-MoE width hits an expert-bandwidth wall well before compute saturation.}
  \item \textbf{Retirement of 33 Bit-Exact 5+1+1 Tree-Attention Kernels:} Offline simulation predicted $\sim 5\%$ OOD gain from packing a 5+1+1 tree inside eight slots. We built 33 bit-exact kernels passing 0-ULP and sanitizer checks, yet every tree mode regressed across unseen compiler, distributed-systems, and long-CoT prompts (up to $-118$\,tok/s on answers) because offline proxies omitted forfeited linear Block Verification gains and 40-layer row-padding overhead (Table~\ref{tab:falsifications}); all 33 kernels were retired. \emph{Lesson: offline proxies may filter candidates, never promote them.}
  \item \textbf{Full-Rank Draft Finetuning and Seven Microarchitectural Traps:} Unfreezing all $\sim 14\text{B}$ round-1 draft experts improved offline loss yet regressed on-policy answer speed ($\sim{-}58$\,tok/s) via routing skew. Seven SGLang microarchitectural candidates failed similarly across three recurring failure modes (Table~\ref{tab:falsifications}): \emph{(a)~harness illusions}, where eager scratch resets masked a 48-CTA router regression that appeared only inside captured graphs; \emph{(b)~graph and occupancy over-engineering}, where $8\times$ subgraph unrolling injected dispatch stalls, global 40-layer Cluster-8 fragmented GPCs (whereas localized Cluster-8 on sparse attention wins), and output+AllReduce fusion halved SM occupancy; and \emph{(c)~cache and thermal inversion}, where aggressive L2 eviction hints forced DRAM reloads, bypassing L2 on private KV evicted the shared Radix prefix, and pre-attention fusion inverted under constant-$P_{\text{TDP}}$ at $\text{BS}{=}64$. \emph{Lesson: on-policy graphed silicon runs must remain the sole promotion gate.}
  \item \textbf{Non-Transferability of Dense and Large-EP Recipes:} External open-source speculative mechanisms failed to transfer verbatim to single-stream TP8 sparse MoE: EP warp schedulers (Weave) find zero duplicate tokens across ranks while adding heavy overhead; shared-sparse-KV drafters (DFly2) cap block width too narrowly; and pre-sampling rejection gates (DICE) yield negligible lift under holistic Block Verification (Table~\ref{tab:falsifications}). \emph{Lesson: audit external recipes against the target parallelism and verification contract before porting.}
  \item \textbf{Recurrent-Depth Probe (Looped-DeepSeek-V4.1-Flash) vs.\ Forward Cyclic Drafting (DLoop):} Whereas DLoop cycles \emph{forward} across future tokens in a lightweight draft head, inward recurrent-depth models (open-source Looped-DeepSeek-V4.1-Flash~\cite{loopeddeepseek2026}) iterate \emph{inward} through core target layers for $R_{\text{loop}}$ passes. Even after fusing $>600$ adapter operators to land within $\sim 2\%$ of the $+30\%$ kernel floor, an uncapped 128K LiveCodeBench v6 subset ($T{=}1.0$) showed the updated recurrent-depth adapter matching stock accuracy at $+45\%$--$+121\%$ wall time, cutting thinking only $-15\%$ against a $\sim 37\%$ breakeven (Table~\ref{tab:falsifications}). \emph{Lesson: inward recurrence is a test-time compute tradeoff, not a free decoding speedup.}
\end{enumerate}

\subsection{Hardware and Observability Co-Design Recommendations}
\label{sec:codesign}

Following the co-design lens of DeepSeek-V3~\cite{deepseek2024v3}, our 120-day campaign exposes three concrete accelerator gaps:
\begin{enumerate}
  \item \textbf{First-Class In-Kernel Instruction Timelines:} Most low-level tuning inefficiency stemmed from limited intra-kernel visibility rather than algorithmic difficulty; native low-overhead warp timelines and documented locality-domain controls would compress weeks of blind tuning into hours.
  \item \textbf{Native Multi-Rank Collective Profiling:} Single-GPU replay profilers struggle across 4--8 rank collectives; first-class multi-rank PM sampling and synchronized global-timer correlation across peer fabrics are urgently needed.
  \item \textbf{Documented Hardware Cost Contracts:} Publishing explicit contracts for SMEM carveout flush penalties, multicast reduction semantics, and constant-TDP throttling curves would shorten the recurring hardware--software ping-pong.
\end{enumerate}

% ============================================================================
\section{Limitations, Related Work, Outlook, and Conclusion}
\label{sec:closing}
% ============================================================================

\subsection{Limitations}
\label{sec:limitations}

Four clear boundaries bound our conclusions: \emph{platform and topology dependence}, as absolute step latencies, SM-wave knees, and constant-TDP thresholds depend on our eight-GPU platform and DeepSeek-V4.1-Flash topology and must be re-measured on new silicon or models; \emph{cohort, workload, and ablation scope}, as headline 1214 Fixed8k ($\sim 3.25\text{k}$), natural-EOS reasoning ($\sim 2.2\text{k}$), and $950\text{K}$ ($1.83\text{k}$) measure distinct workloads, public accuracy is anchored on 1017 alongside 1214's 0-ULP and $\Delta\text{NLL}{=}0.0$ gates, and standalone post-capture SASS OFF-vs-ON deltas on the unified 1M engine or M0 vs.\ non-DLoop stock SGLang remain open---moreover, while step-latency compression is workload-universal, headline $3\text{k}{+}$\,tok/s regimes additionally depend on high-acceptance coding/WebDev and post-\texttt{</think>} blueprint expansion (Section~\ref{sec:bs1-eval}), whereas open-ended high-entropy chat and translation benefit primarily from step-latency reduction; \emph{finite-precision associativity}, where frozen base weights and $\Delta\text{NLL}{=}0.0$ certify scoring equivalence while dynamic width switches induce $\sim 5\times 10^{-6}$ total-variation shifts from tiled GEMM reduction order~\cite{llm42_2026,heal2026}; and \emph{strictly lossless scope}, as lossy speculative presets fall outside this report.

\subsection{Related Work and Outlook}
\label{sec:related}

\paragraph{Low-Latency MoE Engines and Serving Infrastructure.}
Dedicated single-stream engines and superoptimizers pioneered ultra-low-latency MoE decoding: TileRT~\cite{tileai2025tilert} introduced tile-level runtime orchestration, Mirage/MPK~\cite{wu2025mirage} compiled decode steps into persistent megakernels alongside structured protocol-auditing playbooks, and Baseten's deepseek-ultrafast~\cite{baseten2026ultrafast} proved that fine-grained hardware PDL relays outperform monolithic megakernels in Rust/CUDA. Alongside semi-autoregressive drafting (DSpark~\cite{dspark2026}) and looped speculative drafting (DLoop~\cite{dloop2026}; cf.\ contemporaneous looped diffusion drafting D-Loop~\cite{dloop_diff2026}), we unify these advances directly inside general-purpose serving atop SGLang~\cite{zheng2024sglang}. Broader serving and kernel foundations include paged KV caching in vLLM~\cite{kwon2023vllm}, IO-aware attention and FP8/FP4 primitives in FlashAttention~\cite{dao2022flashattention,shah2024flashattention3}, FlashInfer~\cite{ye2025flashinfer}, FlashMLA~\cite{deepseek2025flashmla}, and DeepGEMM~\cite{deepseek2025deepgemm} (both directly executed in our stack), PD disaggregation in DistServe~\cite{zhong2024distserve} and Mooncake~\cite{qin2025mooncake}, and co-design plus negative-result reporting in DeepSeek-V3 and DeepSeek-R1~\cite{deepseek2024v3,deepseek2025r1}.

\paragraph{Speculative Decoding and Sparse-MoE Verification.}
Lossless rejection sampling~\cite{leviathan2023fast} and Block Verification~\cite{sun2024block} anchor our exact-distribution contract alongside feature-level and tree drafters such as EAGLE~\cite{li2024eagle,li2025eagle3} and Sequoia~\cite{chen2024sequoia}. Recent sparse-MoE speculation studies examine expert budgeting, adaptive verification, expert-byte bandwidth, and draft trees~\cite{moespec2026,evict2026,treespark2026,deepseekv4tree2026,moe_expert_bytes2026,moe_better_predicted2026}; our silicon measurements complement them by decomposing verification cost into smooth active-expert union growth and schedule-dependent SM-wave quantization steps.

\paragraph{Automated Kernel Evolution, Diagnostic Playbooks, and Binary Tooling.}
Programmable kernel synthesis and continual-compilation serving connect our work to TileLang~\cite{wang2025tilelang}, Together Compiler~\cite{together2026compiler}, and RSInfer~\cite{rsinfer2026}. Alongside exploratory tile-resource modeling via TileSight~\cite{mo2026deepstack}, our offline workflow for IKET warp tracing, per-PC Nsight Compute export, barrier auditing, and paired statistical gates adapted concrete open-source playbooks from $\mu$Smith~\cite{ding2026musmith}, MLC TIRx Harness~\cite{mlc2026tirx}, MIT HAN Lab's \texttt{ncu-report-skill}~\cite{hanlab2026ncuskill}, Mirage/MPK~\cite{wu2025mirage}, KAI-Pichu~\cite{accion2026kaipichu}, GEAK~\cite{amd2026geak}, KernelAgent~\cite{meta2026kernelagent}, and \texttt{cuda-optimized-skill}~\cite{kernelflow2026cudaopt}, evaluated alongside execution-verified agent benchmarks~\cite{kernelbench2025,isobench2026}. Our observability stack and audited post-capture scheduling build on machine-code control-code studies, binary assemblers, dynamic instrumentation, power modeling, and determinism analyses~\cite{sassctrl2026,f2asm2026,warpline2026,wattgpu2026,llm42_2026,heal2026,batchspec2025,villa2019nvbit,cubit2026,huang2026gwatch,edmcman2026nvdisasmre,nvidia2024nsight}.

\paragraph{Outlook: Low-Batch Frontier, Supernode Scale-Up, and Open Community Exploration.}
Our current unified engine is far from optimal, particularly in the practical low-to-medium concurrency regime ($\text{BS} < 64$, e.g., $\text{BS}{=}4$--$32$) where interactive reasoning, multi-agent fleets, and RL rollouts simultaneously demand high per-stream responsiveness and strong aggregate throughput. Substantially more headroom remains in per-request heterogeneous speculative and expert-budget scheduling (generalizing Section~\ref{sec:tp8-eval}'s gated slot donation so high-entropy streams do not inflate $U(\text{BS}\cdot W)$), medium-$M$ ($16$--$256$) regime-specialized kernels with micro-batch communication overlap, and CUDA-graphed single-token speculative extension with PD disaggregation to eliminate the $\text{BS}{=}32$ churn knee. Moreover, our study is bounded to single eight-GPU nodes without access to supernode-scale high-bandwidth scale-up fabrics, where wider EP/TP topologies and rack-scale memory domains could reshape the low-batch latency--throughput Pareto frontier altogether. We view this report as an initial data point and warmly welcome broader industry and community exploration, analysis, and open sharing along these directions.

Over longer horizons, microsecond gains on any single accelerator generation are transient. Order-of-magnitude leaps toward instantaneous interactive serving will come from three converging fronts: high-level tiled compilers coupled with verifiable search; architecture--system co-design raising the physical ceiling via latent-space reasoning and parallel diffusion decoding (where our DiffusionGemma probe already hit $\sim 8\text{k}$\,tok/s); and memory-wall-breaking accelerators combining 3D-stacked bandwidth, near-memory compute, and large on-chip SRAM.

\subsection{Conclusion}
\label{sec:conclusion}

Fenjue \& Sharinga closes the divide between bare-metal single-stream runtimes and general-purpose batch serving engines. By unifying 40-layer hardware-PDL relays, five-branch Device Burst Graphs with frozen-backbone DLoop, exact pigeonhole \texttt{BlockAmax-Skip}, and constant-$P_{\text{TDP}}$ energy-first batch gating inside one zero-intrusion stack atop vanilla upstream SGLang---built and verified over 120 days via an automated Dual-Loop Verifiable Evolution factory with zero lines of human-written kernel code---we deliver extreme lossless $\text{BS}{=}1$ speed, $1\text{M}$-context capacity, and monotonic scaling through $\text{BS}{=}64$ without modifying any base model weights. Architecture sets the physical ceiling; disciplined observability, sub-minute verifiable exploitation, and crucible-gated exploration turn approaching that ceiling into a portable, compounding discipline.

Beyond the final serving numbers, the 120-day iterative journey itself proved to be an invaluable engineering experience: every dead end falsified on silicon, every subtle synchronization race caught by our verifiers, and every measurement pitfall corrected along the way shaped the system as much as the winning kernels. Indeed, this technical report was drafted with AI assistance directly grounded in that continuous iteration ledger. Looking ahead, we plan to continue distilling reusable agent skills, verification harnesses, and concrete root-cause problem-solving methodologies from this trajectory and share them with the community in focused follow-up papers.

\section*{Acknowledgments}
We are deeply grateful to the authors and communities behind SGLang~\cite{zheng2024sglang}, TileRT~\cite{tileai2025tilert}, Baseten (\texttt{deepseek-ultrafast})~\cite{baseten2026ultrafast}, DLoop~\cite{dloop2026}, DSpark~\cite{dspark2026}, and DeepSeek-AI~\cite{deepseek2024v3,deepseek2025r1,deepseek2025flashmla,deepseek2025deepgemm,deepseek2026v41flash} for generously sharing pioneering serving architectures, persistent tile-level execution pipelines, hardware-PDL handoff designs, and speculative-drafting ideas that directly inspired and enabled this work. We equally thank the broader compiler, verification, binary-analysis, observability, and agentic-kernel communities---including DeepStack/TileSight~\cite{mo2026deepstack}, Together Compiler~\cite{together2026compiler}, RSInfer~\cite{rsinfer2026}, Block Verification~\cite{sun2024block}, and all open-source tool and methodology contributors cited in Section~\ref{sec:related}---whose public frameworks and diagnostic practices made our end-to-end silicon verification possible.

\FloatBarrier
\setlength{\bibsep}{2.0pt plus 0.5pt}
\bibliographystyle{plainnat}
\bibliography{refs}

\end{document}